\documentclass[10pt, conference, letterpaper]{IEEEtran}
\usepackage{graphicx}
\usepackage{epstopdf}
\usepackage{cite}
\usepackage{algorithmic}
\usepackage{graphicx}
\usepackage{textcomp}
\usepackage{xcolor}
\usepackage[table]{xcolor}
\usepackage{enumitem,kantlipsum}
\usepackage{comment}
\usepackage{url}
\usepackage{amsthm}
\usepackage{balance}

\usepackage{subcaption}
\usepackage{multirow}
\usepackage{setspace}
\usepackage{amssymb}

\usepackage{soul}

\usepackage{mathtools}
\usepackage{booktabs}

\newtheorem{thm}{Theorem}
\newtheorem{lem}{Lemma}

\theoremstyle{remark}

\theoremstyle{definition}
\newtheorem{defi}{Definition}

\usepackage{fixltx2e}
\usepackage{accents}

\usepackage{mathtools}
\usepackage{bbm}
\usepackage{comment}

\usepackage[linesnumbered,ruled,vlined]{algorithm2e}

\newcommand{\methodname}{\textit{ADE}\xspace}

\usepackage[tr]{optional}

\MakeRobust{\underaccent}
\def\BibTeX{{\rm B\kern-.05em{\sc i\kern-.025em b}\kern-.08em
		T\kern-.1667em\lower.7ex\hbox{E}\kern-.125emX}}

\begin{document}
	
\title{\methodname: A Validation-Free Method for Evaluating Generalizability in Vertical Federated Learning}




	\author{\IEEEauthorblockN{Weijie Liu\textsuperscript{1}, Xinchen Zhang\textsuperscript{2}, Zhihan Jiang\textsuperscript{1}, Jinze Li\textsuperscript{1}, Xiaoxi Zhang\textsuperscript{3}, Edith C.H. Ngai\textsuperscript{1}, }
		\IEEEauthorblockA{
			 \textsuperscript{1}The University of Hong Kong, \textsuperscript{2}Northeastern University, \textsuperscript{3}Sun Yat-sen University, \\
			\{liuwj0817, zhjiang, lijinze-hku\}@connect.hku.hk, zhangxinchen@cse.neu.edu.cn\\
			zhangxx89@mail.sysu.edu.cn, chngai@eee.hku.hk} \vspace{-6mm} 
        \thanks{Edith C.H. Ngai is the corresponding author. This work was supported by the UGC General Research Fund no. 17209822, UGC Theme-based Research Scheme T45-701/22-R, and the Innovation and Technology Commission Fund no. ITS/383/23FP from Hong Kong.}
 }
 
    \IEEEoverridecommandlockouts
    \maketitle
	\IEEEpubidadjcol	
	\begin{abstract}

        Vertical Federated Learning (VFL) has gained significant attention for enabling multiple parties to collaboratively train models using their respective partial feature sets without sharing sensitive data. In evaluating VFL models, generalizability is a critical aspect as models must ensure robust performance on unseen data across heterogeneous and partitioned feature spaces. The standard practice of assessing generalizability often sets aside a validation set from the training set, which degrades model performance and introduces additional communication overhead in VFL. Existing alternative methods tend to require centralized inspection of model parameters or a complete training set, which are infeasible in VFL settings. To bridge this gap, we propose a comprehensive and unified method, \methodname, to evaluate model generalizability in VFL by analyzing the distribution of embeddings through a set of analytical metrics: Alignment for intra-class compactness, Divergence for the magnitude of the inter-class distance vector, and Evenness for the direction of the inter-class distance vector. These metrics jointly enable a thorough evaluation of the model generalizability. Theoretical analysis and extensive experiments demonstrate that our proposed metric more accurately captures the generalizability of VFL models than using a validation set, without model performance compromise or introducing extra communication overhead.

	\end{abstract}

	
	\section{Introduction}
Vertical Federated Learning (VFL)~\cite{yang2019federated} emerges as a significant branch in Federated Learning (FL)~\cite{mcmahan2017communication}. Unlike traditional (horizontal) FL, where participating parties own distinct training samples within the same feature space, parties in VFL hold non-overlapping features of the same training samples~\cite{liu2024vertical}. Therefore, VFL is well suited for collaborative model training between enterprises from different industries, where each party holds complementary features of the same users or entities, and privacy regulations restrict direct data sharing. For instance, a commercial bank and an electric company 
 can jointly train a VFL model using transaction records and electricity consumption data, respectively, to assess the business status of startups without sharing their raw data.

\begin{figure}[t]
    \centering
     \includegraphics[width=0.35\textwidth]{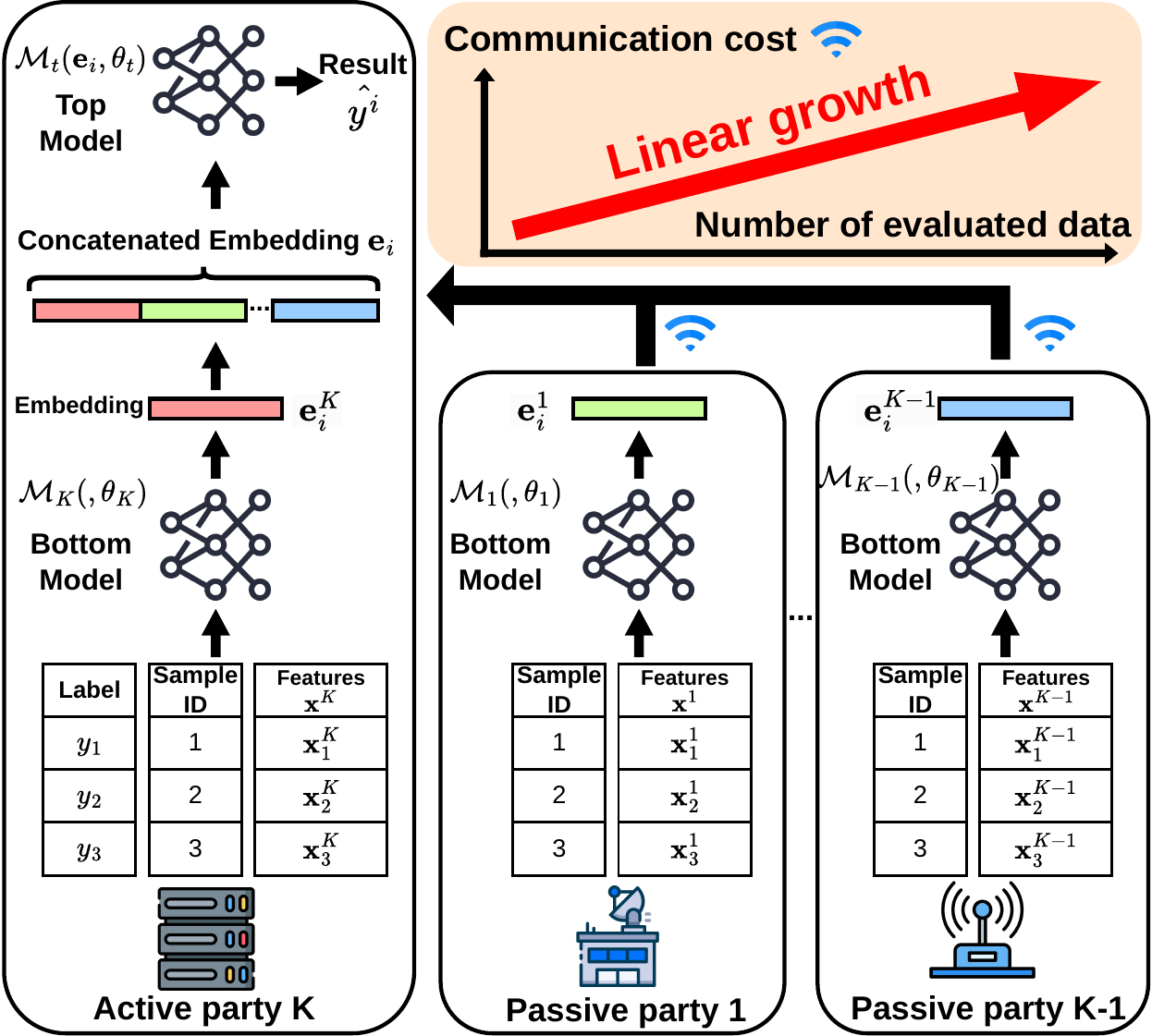}
    \caption{Workflow and communication bottleneck of VFL.} 
    \label{fig:VFL}
    \vspace{-0.5cm}
\end{figure}

\begin{figure}[t]
	\centering
	\includegraphics[width=0.48\textwidth]{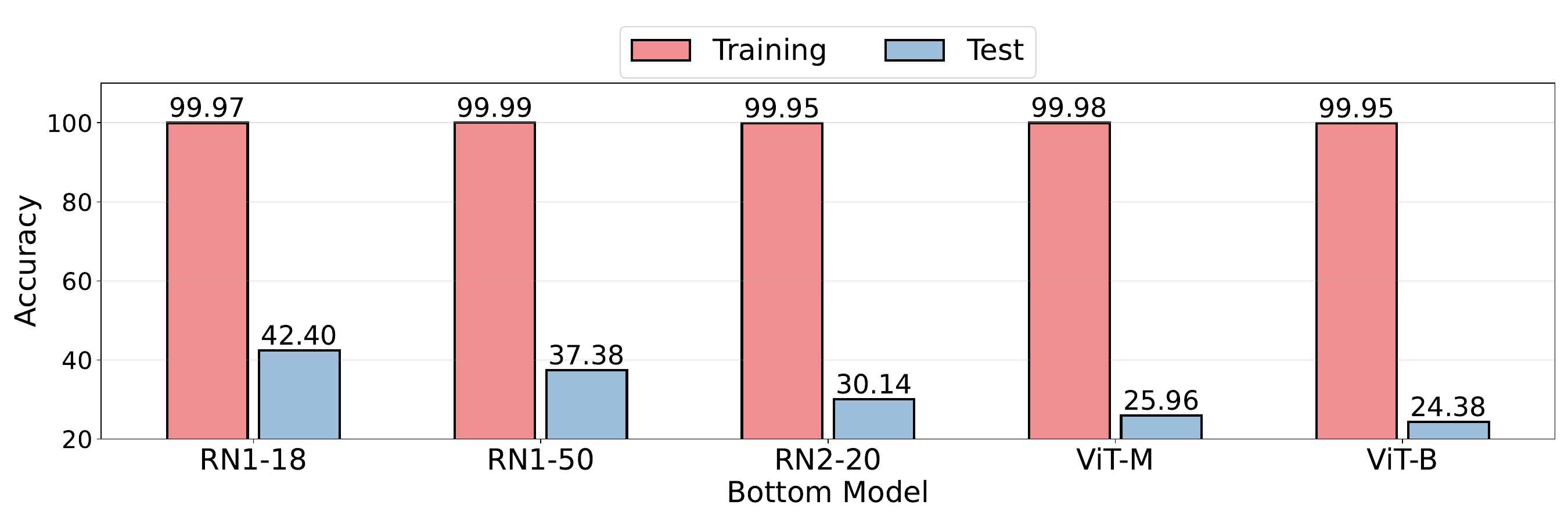}
	\caption{Training and test accuracy on the CIFAR100 dataset with different bottom models. In each setting, all parties use the same bottom model design, either a ResNet (RN1 or RN2, differ in residual block design) or Vision Transformer (ViT), while the top model is fixed to MLP-2 across all settings.}
	\label{fig:cifar100_difftestacc}
        \vspace{-6mm}
\end{figure}

\noindent {\bf Importance of assessing generalizability in VFL.} Generalizability refers to a model’s ability to perform well on unseen test samples from the same task as the training samples.
In VFL, evaluating generalizability is particularly challenging due to the fragmented feature space and the limited view available to each party. 
As a result, VFL models may overfit their local data, achieving misleadingly high training accuracy while performing poorly on unseen data.
As shown in Fig.~\ref{fig:cifar100_difftestacc}, VFL models across different architectural designs can all attain training accuracy exceeding 99\%, whereas their prediction accuracy on unseen test data degrades substantially and diverges considerably across model designs.
This underscores the need for reliable generalization evaluation methods in VFL to guide training and enable robust model selection.



\noindent{\bf Validation dataset limitations.} In conventional deep learning, model generalization is typically assessed using a validation dataset held out from the training dataset. 
Yet in VFL, setting aside data for validation not only reduces the limited training data of each party, potentially degrading model performance, but also introduces additional communication overhead among parties during the validation process. 
As illustrated in Table~\ref{tab:val_cons} and Fig.~\ref{fig:VFL}, increasing the validation set size from 0\% to 20\% of the training set size leads to a consistent decline in test accuracy across all datasets, while the communication cost increases linearly with the size of the validation set. 
Alternative generalization evaluation methods, such as those based on full model inspection~\cite{chatterji2020the} or access to complete training data~\cite{wang2023sharpness}, are infeasible in VFL because they require centralizing all model parameters or the complete feature set at a single party, which conflicts with the privacy-preserving design of VFL.

To bridge this gap, we propose a novel validation-free method, \textbf{\methodname}, for evaluating model generalizability in VFL without sacrificing model performance or communication efficiency. 
\methodname comprises three analytical metrics: \textit{Alignment}, \textit{Divergence}, and \textit{Evenness}. 
Alignment captures intra-class compactness of embeddings from the same class. Divergence measures the magnitude of the inter-class distance vector between embeddings from different classes. Evenness assesses the direction and dimensional information of these inter-class distance vectors. 
These three metrics provide a systematic characterization of the embedding distribution in the embedding space, forming a comprehensive, unified, and reliable method to assess generalization in VFL throughout the entire training lifecycle, both for evaluating whether a model has reached its optimal generalizability during training and for selecting the best model among multiple trained candidates after training. 
Our contributions are summarized as follows: 
\begin{enumerate}[wide, labelwidth=!, labelindent=0pt]
\item \emph{A new perspective to evaluate model generalizability in the VFL paradigm (Section \ref{sec:method_moti})}. 
To the best of our knowledge, this work represents the first attempt to investigate the generalization capability of VFL models through the lens of embedding quality analysis, providing a novel perspective for future research on VFL model generalizability.

\item \emph{A reliable and comprehensive method to quantify the generalizability of VFL models (Section \ref{sec:method_metric})}. 
We propose a unified method, \methodname, for evaluating generalizability in VFL without relying on validation data. The method includes a suite of analytical metrics \textbf{(Alignment, Divergence, and Evenness)} to characterize the distribution of the embeddings.

\item \emph{Theoretical guarantees for embedding-based generalizability evaluation (Section \ref{sec:method_theory})}. 
We provide the first theoretical analysis of model generalization performance in the VFL setting. Specifically, we provide a geometric interpretation of how our proposed analytical metrics reflect VFL model generalizability with theoretical guarantees.

\item \emph{Comprehensive experiments across diverse data modalities and scenarios (Section \ref{sec:exp})}. 
We conduct extensive experiments on four datasets spanning diverse modalities (image, tabular, and graph), covering both training-time generalizability monitoring and post-training model comparison. Across both scenarios, \methodname exhibits near-perfect monotonic correlation with model generalizability, without compromising model performance or introducing extra communication overhead.


\end{enumerate}

\begin{table}[t]
\caption{Degrading final model test accuracy with the increase of validation set sizes. 0\%, 5\%, 10\%, 20\% are the ratio of validation set size to the complete training set size.}
\centering
\begin{small}
\begin{tabular}{ccccc}
\toprule
  Dataset & \textbf{0\%} & \textbf{5\%} & \textbf{10\%} & \textbf{20\%} \\ 
\midrule
\begin{tabular}[c]{@{}c@{}}CIFAR100\\ ResNet-18\end{tabular}                  
& 42.40\% 
& \begin{tabular}[c]{@{}c@{}}41.23\%\\ (-1.17\%)\end{tabular} 
& \begin{tabular}[c]{@{}c@{}}40.44\%\\ (-1.96\%)\end{tabular} 
& \begin{tabular}[c]{@{}c@{}}38.61\%\\ \textbf{(-3.79\%)}\end{tabular} 
\\ 
\midrule
\begin{tabular}[c]{@{}c@{}}Cancer\\ MLP2-32\end{tabular}                     
& 93.86\% 
& \begin{tabular}[c]{@{}c@{}}91.23\%\\ (-2.63\%)\end{tabular} 
& \begin{tabular}[c]{@{}c@{}}88.60\%\\ (-5.26\%)\end{tabular}  
& \begin{tabular}[c]{@{}c@{}}79.82\%\\ \textbf{(-14.04\%)}\end{tabular} 
\\ 
\midrule
\begin{tabular}[c]{@{}c@{}}Cora\\ GCN-256\end{tabular}                            
& 81.68\% 
& \begin{tabular}[c]{@{}c@{}}81.14\%\\ (-0.54\%)\end{tabular} 
& \begin{tabular}[c]{@{}c@{}}80.72\%\\ (-0.96\%)\end{tabular} 
& \begin{tabular}[c]{@{}c@{}}70.86\%\\ \textbf{(-10.82\%)}\end{tabular} 
\\ 
\bottomrule
\end{tabular}
\end{small}
\label{tab:val_cons}
\vspace{-0.5cm}
\end{table}

	\section{System Model}
\label{sec:pre}

We consider a classic VFL system~\cite{yang2019federated} with a feature-partitioned training dataset $\mathcal{D}=\{(\mathbf{x}_i, y_i)\}_{i=1}^N$ with $N$ data samples across $K$ parties, 
where $\mathbf{x}_i\in\mathbb{R}^{1\times d_f}$ and $y_i$ are the complete feature vector and the label of data $i$. As shown in Fig.~\ref{fig:VFL},  each party $k\in[K]$ possesses a portion of the feature vector of all data: $\{\mathbf{x}_i^k\in\mathbb{R}^{1\times d_f^k}\}_{i=1}^{N}$, where $d_f^k$ is the length of the feature owned by party $k$ and $\sum_{k=1}^K d_f^k = d_f$. We denote the $K_{th}$ party as the {\it active party}, the only party that owns the labels of all data $\{y_i\}_{i=1}^N$, whose dataset is defined as $\mathcal{D}^K \triangleq \{\mathbf{x}^K_i, y_i\}_{i=1}^N$. Other parties with no labels are called {\it passive parties}, each of which has a dataset $\mathcal{D}^k \triangleq \{\mathbf{x}_i^k\}_{i=1}^N$. 
We define $\mathcal{M}_k(\cdot,\theta_k)$ and $\mathcal{M}_t(\cdot,\theta_t)$ as the bottom model of party $k$ and the top model, where $\theta_k$ represents the {\em bottom model parameter} in each party $k\in[K]$, and $\theta_t$ stands for the {\em top model parameter} exclusively owned by the active party.

We introduce the workflow of VFL in Fig.~\ref{fig:VFL}. Each bottom model in party $k$ first extracts information from the local features and generates an embedding $\mathbf{e}_i^k = \mathcal{M}_{k}(\mathbf{x}_i^k,\theta_k) \in \mathbb{R}^{d_k}$ for every data $i$, serving as a feature extractor. Then all the passive parties $k\in[K-1]$ upload embeddings to the active party who then generates the unified embedding $\mathbf{e}_i = [\mathbf{e}_i^1, \mathbf{e}_i^2, ..., \mathbf{e}_i^K] \in \mathbb{R}^{d}$ of data $i$ by concatenating embeddings $\mathbf{e}_i^k$ from all parties $k\in[K]$, and the dimension of $\mathbf{e}_i$ satisfies $d = \sum_{k=1}^K d_k$. The concatenated embedding $\mathbf{e}_i$ is forwarded through the top model $\mathcal{M}_t$ to output the final result $\hat{y_i}=\mathcal{M}_{t}(\mathbf{e}_i, \theta_t)$. 
This system model is widely regarded as canonical in VFL research and deployment~\cite{liu2024vertical}. Specialized variants such as label-scarce~\cite{zhang2024toward} and misaligned VFL~\cite{xi2025private}, where labels are limited or samples are misaligned across parties, lie outside the scope of this paper. Further, unlike horizontal FL, VFL typically involves only a small number of participating parties. In leading VFL benchmarks~\cite{zouvflair} and practical deployments~\cite{shi2023vertical}, the party count is usually $K=2$ to $4$. Scaling VFL to many parties is often impractical. First, over-partitioning features induces severe fragmentation that destabilizes optimization and causes convergence failure. Second, assembling many parties with complementary features over the same set of entities is difficult in practice.
        \section{Methodology}
\label{sec:method}
In this section, we first introduce a new perspective for assessing model generalizability without a held-out validation set (\S \ref{sec:method_moti}). Building on it, we propose \methodname, an evaluation metric that characterizes model generalizability through embedding distribution (\S \ref{sec:method_metric}). Last, we provide theoretical analysis of how \methodname reflects VFL model generalizability (\S \ref{sec:method_theory}).

\subsection{A New Perspective on VFL Model Generalizability}
\label{sec:method_moti}
\begin{figure}[t]
	\centering
        \includegraphics[width=0.48\textwidth]{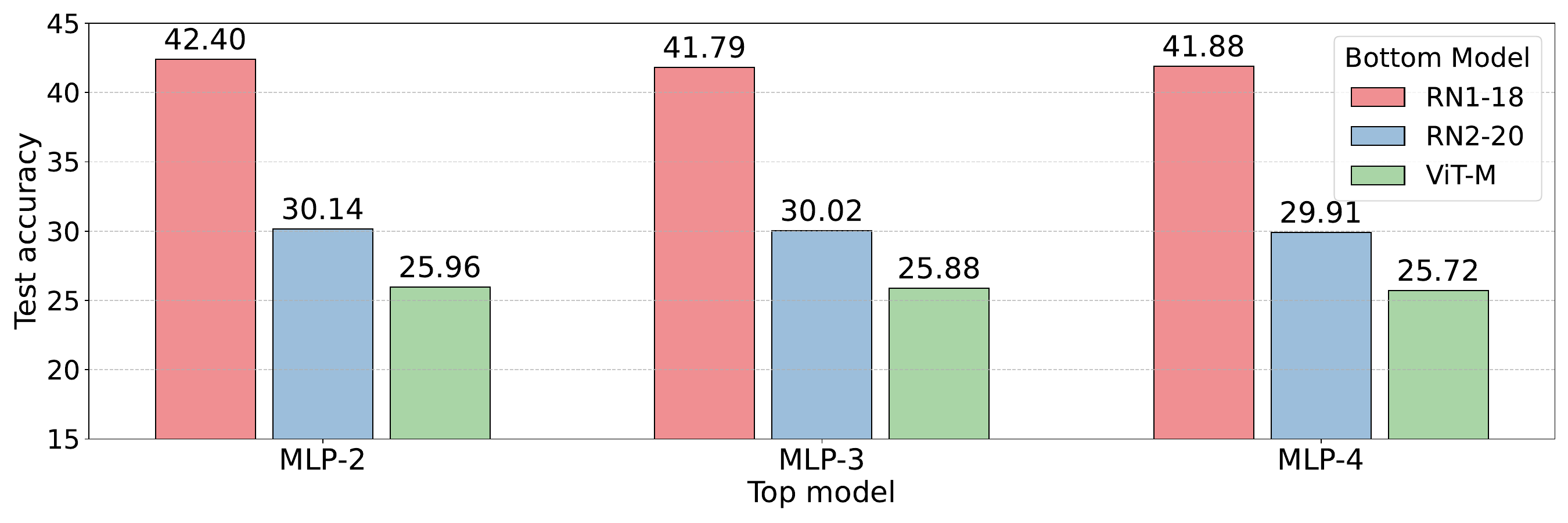}
	\caption{Test accuracy on CIFAR100 dataset using diverse bottom and top models (RN: ResNet, ViT: Vision Transformer).}
	\label{fig:top_bottom_diff}
        \vspace{-0.5cm}
\end{figure}
\noindent\textbf{Critical role of the bottom model and its  embedding.} We compare the contribution of the bottom and top models to generalizability on CIFAR100 dataset. We pair three bottom-model architectures (ResNet-18, ResNet-20, and ViT-M) with three top-model MLP designs (MLP-2, MLP-3, MLP-4). We vary MLP depth rather than architecture to describe distinct top-model capacity, since MLPs are commonly used as top models in VFL benchmarks and applications~\cite{zouvflair} and other top-model designs often fail to converge. As shown in Fig.~\ref{fig:top_bottom_diff}, VFL models sharing a bottom model but differing in top model vary minimally in test accuracy (0.1\%-0.6\%). In contrast, fixing the top model and varying the bottom model yields pronounced disparities (4\% to 16\%). This indicates that bottom models play a more crucial role than top models in determining models' generalizability. As embeddings are generated by bottom models, their quality may serve as a reliable indicator of model generalizability in VFL.

\begin{figure}
    \centering
    \includegraphics[width=0.9\linewidth]{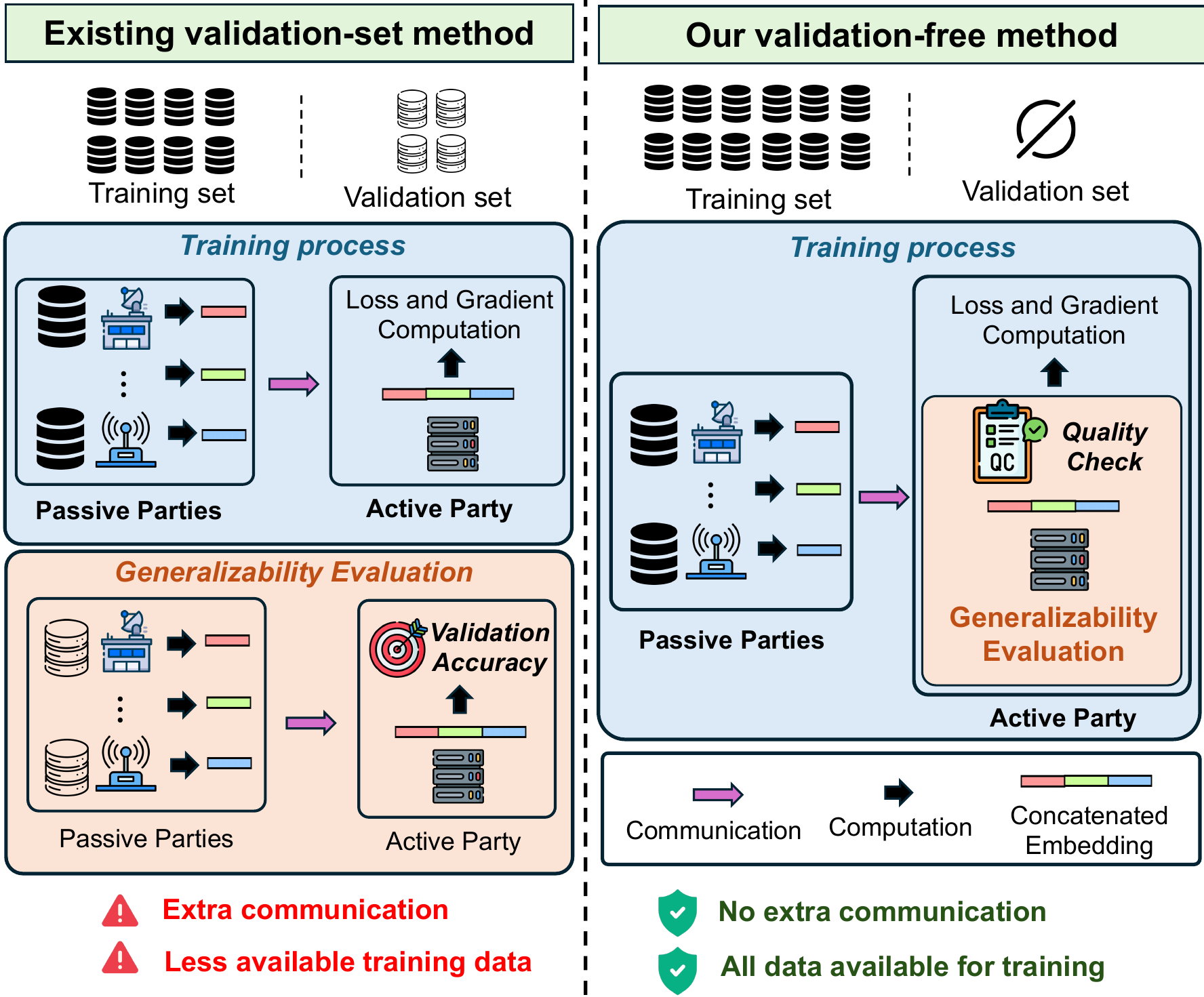}
    \caption{Existing validation-set method (Left) versus our validation-free method (Right) for generalizability evaluation.}
    \label{fig:method_compare}
            \vspace{-0.6cm}
\end{figure}

We emphasize that this correlation between bottom-model embeddings and VFL model generalization is significant. The prior consensus~\cite{liu2024vertical} was that using the training set alone cannot distinguish model generalizability, given that VFL models perform indistinguishably on training data (see Fig.~\ref{fig:cifar100_difftestacc}). However, our finding reveals that the quality of embeddings produced by bottom models from training data can be a reliable indicator of model generalizability, thereby eliminating the dependency on a held-out validation set. 
We compare the existing validation-set method against our validation-free method in Fig.~\ref{fig:method_compare}. Our method enables VFL developers to assess model generalizability by inspecting embedding quality at the active party during regular training, whereas the validation-set method suffers from model degradation and extra communication overhead from the held-out validation set.

\subsection{The ADE Metric Design: Alignment, Divergence, Evenness}
In this section, we introduce our generalizability evaluation method \methodname for evaluating the quality of concatenated embeddings. Hereafter, `embedding' denotes the `concatenated embedding' constructed by all VFL parties' embeddings.
\label{sec:method_metric}

\noindent\textbf{Intra-class embedding metric: Alignment.}
Our metric design follows a straightforward principle: \textit{a higher degree of clustering in the embedding space generated by the feature extractor enables the classifier to establish a more robust decision boundary.} More specifically in VFL, when bottom models generate embeddings with smaller intra-class distance and larger inter-class distance, the top model can form a more robust decision boundary, yielding higher classification accuracy on unseen data samples, \textit{i.e., }better generalizability. Building on this, we introduce the \textit{Alignment} metric to characterize embeddings' intra-class distance. 
\begin{defi}[Alignment of the embedding]
\label{defi:alignment}
    \begin{equation}
    \label{eq:alignment}
        A=\frac{1}{|\mathcal{C}|}\sum_{c\in \mathcal{C}}\frac{1}{n_c}\sum_{\mathbf{e}_i\in \mathbf{E}_c}\left[||\mathbf{e}_i - \bar{\mathbf{e}}_c||_2^2\right],
    \end{equation}
where $\mathcal{C}$ and $|\mathcal{C}|$ represent the set of class $c\in\mathcal{C}$ and the number of classes. Let $\mathbf{E}_c = \{\mathbf{e}_i|\text{data} \,i\, \text{belongs to class}\,c\}$ be the set of embeddings $\mathbf{e}_i$ of class $c$, with size $n_c$. We define the embedding centroid of class $c$ as $\bar{\mathbf{e}}_c = \sum_{\mathbf{e}_i\in \mathbf{E}_c}\frac{\mathbf{e}_i}{n_c}$. 
\end{defi}

\noindent\textbf{Inter-class embedding metric: Divergence and Evenness.}
We define $D$ as the \textit{Divergence} metric to characterize the average inter-class distance between embedding centroids $\bar{\mathbf{e}}_c$ of two different classes $c_1, c_2\in\mathcal{C}$.
\begin{defi}[Divergence of the embedding]
\label{defi:divergence}
    \begin{equation}
    \label{eq:divergence}
        D = 
        \frac{1}{\binom{|\mathcal{C}|}{2}}\sum_{\{c_1, c_2\}\subseteq\mathcal{C},  c_1 \neq c_{2}}\left[\|\mathbf{w}_{c_1c_2}\|^2_2\right],
    \end{equation}
where $\mathbf{w}_{c_1c_2} = \bar{\mathbf{e}}_{c_1} - \bar{\mathbf{e}}_{c_{2}}$ denotes the difference vector between class $c_1$'s and $c_2$'s embedding centroids. 
$\binom{|\mathcal{C}|}{2}$ is the number of all possible combinations of two distinct classes.  
\end{defi}

\begin{figure}[t]
    \centering
     \includegraphics[width=0.45\textwidth]{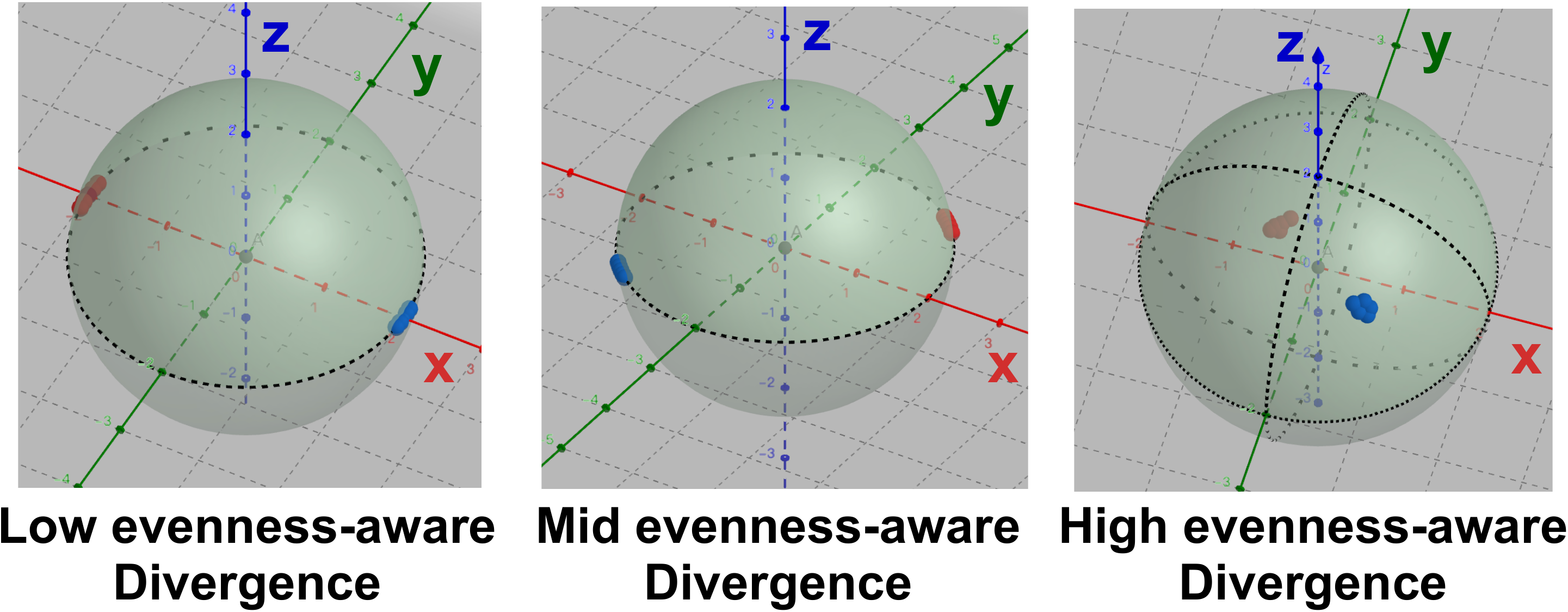}
    \caption{Illustration of different evenness-aware divergence $D_E$.} 
    \label{fig:evenness}
    \vspace{-0.5cm}
\end{figure}

However, \textit{Divergence} only describes the magnitude of the distance vector between embeddings, failing to capture the direction information. We thus introduce \textit{Evenness} as a new concept to yield a more complete characterization of the embedding space. For better explanation, we revisit the definition of the inter-class distance vector $\mathbf{w}_{c_1c_2}$ in Eq.~\eqref{eq:divergence}:
\begin{equation}
\label{eq:centroid_diff}
    \mathbf{w}_{c_1c_2} = \bar{\mathbf{e}}_{c_1} - \bar{\mathbf{e}}_{c_{2}}=[w_{c_1c_2}^{(1)}, w_{c_1c_2}^{(2)}, ..., w_{c_1c_2}^{(d)}] \in \mathbb{R}^d,  c_1\neq c_2,
\end{equation}
The inter-class distance vector $\mathbf{w}_{c_1c_2}$ is determined by both magnitude and direction. While the divergence $D$ captures its magnitude, we propose \textit{Evenness} to characterize its direction. 
A vector with higher evenness spreads more uniformly across dimensions, rather than being dominated by a few extreme elements. 
For instance, vector $[1, 1, 1]$ has higher evenness than $[\sqrt{3}, 0, 0]$. Although having the same magnitude, they point to distinct directions and elements in $[1,1,1]$ are more balanced across dimensions. 
We term this directional property as \textbf{`Evenness'}, and propose the metric \textit{Evenness-aware Divergence} $D_E$ to capture the magnitude (divergence) and direction (evenness) of the inter-class distance vector $\mathbf{w}_{c_1c_2}$.
\begin{defi}[Evenness-aware Divergence value]
\label{defi:even-diverge}
    \begin{equation}
    \label{eq:even-diverge}
        D_{E} = 
        \frac{1}{\binom{|\mathcal{C}|}{2}} \sum_{\{c_1, c_2\}\subseteq\mathcal{C},  c_1 \neq c_{2}}\left[\frac{\|\mathbf{w}_{c_1c_2}\|^2_2}{|w_{c_1c_2}|_{max}}\right],
    \end{equation}
where $|w_{c_1c_2}|_{max}=\mathop{\max}\limits_{j\in[d]}|w_{c_1c_2}^{(j)}|$ represents the maximum absolute value in the inter-class distance vector $\mathbf{w}_{c_1c_2}$. 
\vspace{-2mm}
\end{defi}
Compared to the divergence $D$ in Eq.~\eqref{eq:divergence}, a larger evenness-aware divergence $D_E$ requires that centroids of distinct classes be not only distant (larger $||\mathbf{w}_{c_1c_2}||_2$), but also separated across multiple dimensions (smaller $|w_{c_1c_2}|_{max}$). Fig.~\ref{fig:evenness} shows three levels of $D_E$ in an $\mathbb{R}^3$ embedding space with two classes $c_1$ (red) and $c_2$ (blue). In Fig.~\ref{fig:evenness}-left, $\mathbf{w}_{c_1c_2} = [4,0,0]$ depends primarily on the first dimension, leading to a large $|w_{c_1c_2}|_{max} =4$ and small $D_E$. In contrast, $\mathbf{w}_{c_1c_2} = [2\sqrt{2},2\sqrt{2},0]$ in Fig.~\ref{fig:evenness}-mid and $\mathbf{w}_{c_1c_2} = [\frac{4}{\sqrt{3}},\frac{4}{\sqrt{3}},\frac{4}{\sqrt{3}}]$ in Fig.~\ref{fig:evenness}-right are more balanced across dimensions, with smaller $|w_{c_1c_2}|_{max} =2\sqrt{2}$ and $4/\sqrt{3}$ respectively,  yielding larger $D_E$. Evenness is defined over the embedding dimensions and captures how discriminative information is distributed across the embedding space. It is therefore not invariant to arbitrary reparameterizations of the embedding space and should not be interpreted as a rotation-invariant geometric quantity.

Leveraging the evenness-aware divergence $D_E$ in Eq.~\eqref{eq:even-diverge}, we present the metric $\methodname$ to evaluate model generalizability:  
\begin{equation}
\label{eq:gen_ours}
    \methodname = -\sqrt{A}/{D_E}.
\end{equation}
VFL models with smaller intra-class distance (smaller $A$), larger inter-class distance $||\mathbf{w}_{c_1c_2}||$ with smaller $|w_{c_1c_2}|_{max}$ (larger $D_E$) have a higher $\methodname$ value, indicating better embedding quality and generalizability. The square root of $A$ ensures unit consistency with $D_E$ and \methodname's invariance to embedding scaling. Note that \methodname is built on class-wise embedding structure (centroids, intra-class and inter-class distance) and therefore targets the classification task, the predominant task setting in both VFL benchmarks~\cite{zouvflair} and applications~\cite{liu2024vertical}.

\noindent\textbf{Insight into how evenness affects model generalizability.}
If an inter-class distance vector $\mathbf{w}_{c_1c_2}\in \mathbb{R}^d$ of class $c_1$ and $c_2$ only has large values in certain dimensions (large $|w_{c_1c_2}|_{max}$, smaller $D_E$), the model will over-rely on this limited dimension subset to distinguish embeddings of classes $c_1$ and $c_2$, making it susceptible to distribution discrepancy between training and test sets. 
 Conversely, when  $\mathbf{w}_{c_1c_2}$ is more uniform across dimensions (smaller $|w_{c_1c_2}|_{max}$, larger $D_E$), embeddings from class $c_1$ and $c_2$ can be separated through multiple dimensions, yielding more robust classification performance of VFL models. 
To validate our insight, we provide theoretical analysis in Section~\ref{sec:method_theory} quantifying the joint effect of alignment, divergence, and evenness on generalizability.
\begin{algorithm}[t]
\caption{\methodname-based model generalizability evaluation in the regular VFL training workflow.}
\label{alg:ade}
\KwIn{Feature-partitioned dataset $\mathcal{D}$ across $K$ parties; bottom models $\{\mathcal{M}_k(\cdot,\theta_k)\}_{k=1}^{K}$; top model $\mathcal{M}_t(\cdot,\theta_t)$; training rounds $T$.}
\KwOut{Trained model parameters $\{\theta_k\}_{k=1}^{K}$ and $\theta_t$.}

Initialize model parameters $\{\theta_k\}_{k=1}^{K}$ and $\theta_t$\;

\For{$r=1,2,\ldots,T$}{
    \tcp{Passive parties}
    \ForEach{passive party $k\in[K-1]$ in parallel}{
        \ForEach{data sample $i$}{
            Bottom model $\mathcal{M}_k$ computes the embedding $\mathbf{e}_i^k = \mathcal{M}_k(\mathbf{x}_i^k,\theta_k)$, and uploads $\mathbf{e}_i^k$ to the active party\;
        }
    }
    \tcp{Active party}
    \ForEach{data sample $i$}{
        Bottom model $\mathcal{M}_K$ computes the embedding $\mathbf{e}_i^K = \mathcal{M}_K(\mathbf{x}_i^K,\theta_K)$\;
        Concatenates the embeddings received from passive parties: $\mathbf{e}_i = [\mathbf{e}_i^1,\mathbf{e}_i^2,\ldots,\mathbf{e}_i^K]$\;
        Top model $\mathcal{M}_t$ outputs $\hat{y_i}=\mathcal{M}_t(\mathbf{e}_i,\theta_t)$\;
}
        \textbf{Evaluates generalizability via \methodname in Eq.~\eqref{eq:gen_ours}}\;\label{line:ade}
        Computes loss and gradients, then send gradients to corresponding passive parties\;\label{line:active1}
        Updates top model $\mathcal{M}_t$ and its bottom model $\mathcal{M}_K$\; \label{line:active2}
    \ForEach{passive party $k\in[K-1]$ in parallel}{
        Updates the bottom model $\mathcal{M}_k$\;
    }
}
\vspace{-1mm}
\end{algorithm}

\noindent\textbf{\methodname-based generalizability evaluation in VFL training.} Algorithm~\ref{alg:ade} presents the integration of \methodname into the standard VFL training pipeline. After collecting and concatenating the embeddings uploaded by passive parties, the active party characterizes the concatenated embeddings' distribution and derives the corresponding \methodname score (Eq.~\eqref{eq:gen_ours}) to evaluate generalizability of the current model (Line~\ref{line:ade}). In parallel, following the standard VFL training workflow, the active party computes the training loss and gradients, and updates the model parameters accordingly (Line~\ref{line:active1}--\ref{line:active2}).

\noindent\textbf{Comparison to contrastive loss (CL).} 
Contrastive loss (CL)~\cite{khosla2020supervised} also involves intra-class and inter-class distance. However, CL describes only the magnitude of embedding distances, whereas our \methodname captures both magnitude and direction, providing a more comprehensive characterization of the embedding space. We validate theoretically (Section \ref{sec:method_theory}) and empirically (Section \ref{sec:exp}) that this directional information overlooked by CL is crucial for reflecting model generalizability. Beyond this distinction, CL and \methodname also differ in their primary roles: CL typically serves as a regularizer to improve generalizability, whereas \methodname is designed to assess generalizability. Nevertheless, in Section~\ref{sec:exp}, we show that \methodname can also be employed as a regularizer and outperforms CL in improving VFL model generalizability.



\subsection{Theoretical Analysis}
\label{sec:method_theory}
In this section, we provide theoretical analysis of how our proposed metrics (alignment, divergence, and evenness) describe VFL model generalizability. We first present Theorem~\ref{thm:main} to formalize their relationship in a binary-class setting, and then extend it to the general multi-class setting in Theorem~\ref{thm:multi}. 

We define the embedding as $\mathbf{e} = [e^{(1)}, ..., e^{(d)}] \in \mathbb{R}^d$, 
\begin{figure}[t]
    \centering
     \includegraphics[width=0.35\textwidth]{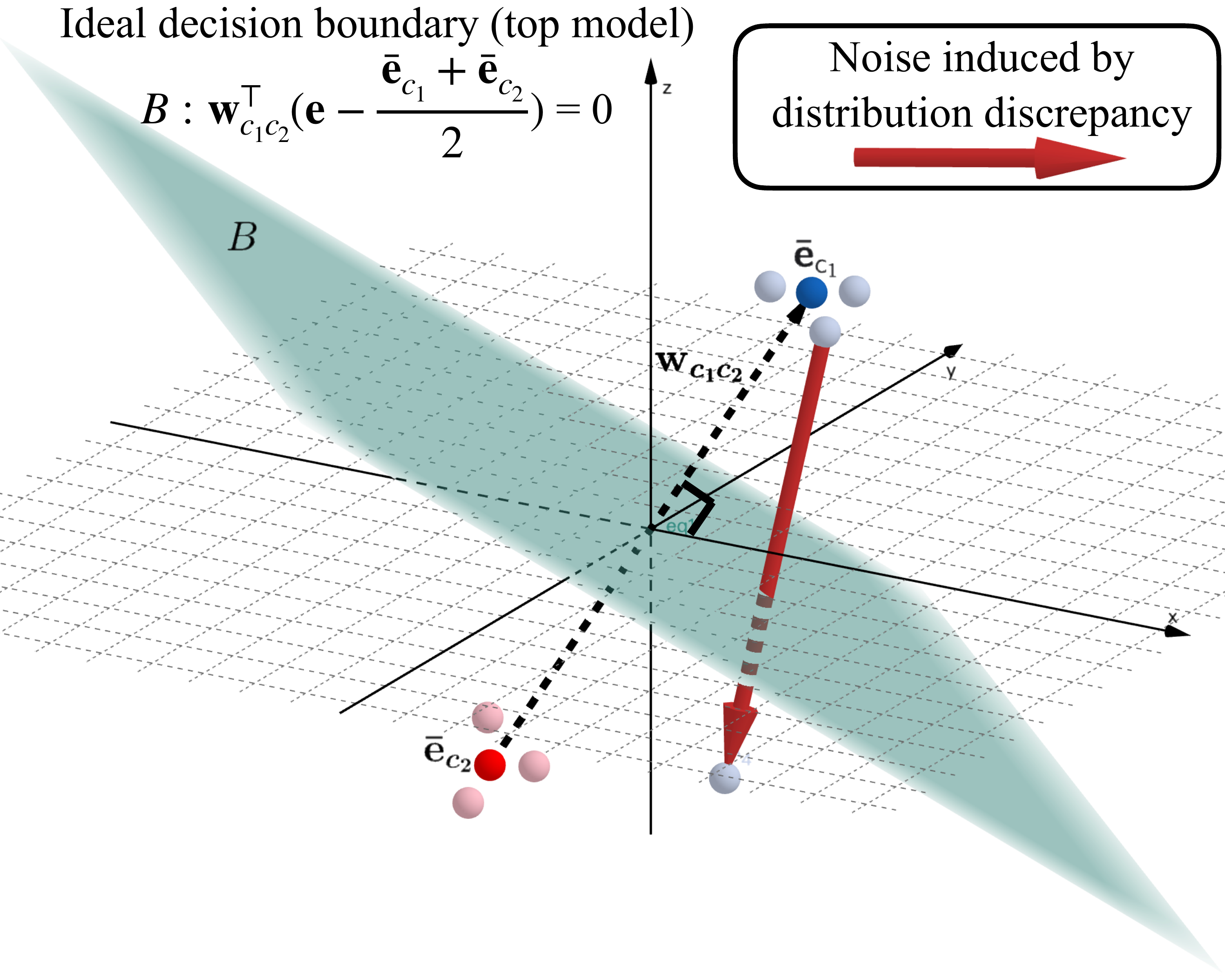}
    \caption{Illustration of the noise-perturbed embedding space.}
    \label{fig:theorm}
    \vspace{-0.5cm}
\end{figure}
and we consider a binary classification task in the embedding space $\mathbb{R}^3$ for better illustration. As depicted in Fig.~\ref{fig:theorm}, two distinct clusters denote the embeddings from class $c_1$ (blue) and class $c_2$ (red). The bold dots are the embedding centroids $\bar{\mathbf{e}}_{c_{1}}$ and $\bar{\mathbf{e}}_{c_{2}}$, and $\mathbf{w}_{c_1c_2}$ denotes the inter-class distance vector.  

Next, we show how to quantify the model generalizability through the lens of embedding space. Training and test data often have distribution discrepancies, leading to drifts in the embedding space (red arrow in Fig.~\ref{fig:theorm}). 
We formulate this embedding drift as noise $\mathbf{n}=[n^{(1)}, n^{(2)}, ..., n^{(d)}]\in\mathbb{R}^{d}$,
where each $n^{(j)}, j=1, 2, ..., d$ is modeled as an independent gaussian random variable with zero mean but varying variance $\sigma_j^2$, \textit{i.e.,} $n^{(j)}\sim N(0, \sigma_j^2)$. This allows different dimensions to exhibit varying levels of perturbation.
We then define a hyperplane $B: \mathbf{w}_{c_1c_2}^\top\left(\mathbf{e}- \frac{\bar{\mathbf{e}}_{c_{1}} + \bar{\mathbf{e}}_{c_{2}}}{2}\right) = 0$, perpendicular to the inter-class distance vector $\mathbf{w}_{c_1c_2}$ and passing through the midpoint of two embedding centroids $\bar{\mathbf{e}}_{c_{1}}$ and $\bar{\mathbf{e}}_{c_{2}}$. $B$ provides an idealized binary decision boundary between two embedding clusters~\cite{chauhan2019problem}. Although $B$ cannot represent arbitrary nonlinear VFL top-model boundaries, it provides a tractable and interpretable surrogate for establishing a straightforward theoretical connection between model generalizability and the embedding distribution. Therefore, we can quantify the model generalizability \textit{by the probability $P_{c_1c_2}$ that embeddings of classes $c_1$ and $c_2$ cross to the wrong side of the decision boundary $B$.} 
A lower $P_{c_1c_2}$ indicates that the model is less prone to misclassification under the train-test distribution discrepancies, indicating better model generalizability. We derive the upper bound of $P_{c_1c_2}$ in Theorem~\ref{thm:main} and demonstrate how \methodname affects $P_{c_1c_2}$.  We first introduce $A_c$ and $s_c$ for Theorem~\ref{thm:main}.  
\begin{defi}[Alignment of the embeddings from class $c$]
\label{defi:align_single}
    \begin{equation}
    \label{eq:align_single}
        A_c=\frac{1}{n_c}\sum_{\mathbf{e}_i\in \mathbf{E}_c}\left[||\mathbf{e}_i - \bar{\mathbf{e}}_c||_2^2\right],
    \end{equation}
where $\mathbf{E}_c$ is the set of embeddings $\mathbf{e}_i$ in the same class $c$, with size $n_c$. While alignment $A$ in Eq.~\eqref{eq:alignment} describes the average intra-class distances across all classes, $A_c$ in Eq.~\eqref{eq:align_single} denotes the average intra-class distance of embeddings within class $c$.
\end{defi}
\begin{lem}[Maximum Intra-class Distance to the Centroid]
\label{lem:s}
    Given the $A_{c}$ and quantity $n_c$ of embeddings from class $c$, the upper bound $s_{c}$ of the largest L2-distance between the embedding $\mathbf{e}_i\in\mathbf{E}_c$ of class $c$ and its class centroid $\bar{\mathbf{e}}_c$ is:
\begin{equation}
\label{eq:s_c}
    \mathop{\max} ||\mathbf{e}_i - \bar{\mathbf{e}}_c||_2 \leq  \sqrt{A_c(n_c-1)} = s_{c}
\end{equation}
\end{lem}
\begin{proof}[Proof]
    Let $\mathbf{e}_{max}$ be the embedding farthest from the centroid $\bar{\mathbf{e}}_c$ and $s_{max}$ be the corresponding L2-distance. 
    \begin{equation}
    \label{eq:sc_app}
        s_{max} = \mathop{\max} ||\mathbf{e}_i - \bar{\mathbf{e}}_c||_2 =||\mathbf{e}_{max} - \bar{\mathbf{e}}_c||_2.
    \end{equation}
     The deviations of $\mathbf{e}_i$ of class $c$ from their centroid $\bar{\mathbf{e}}_c$ satisfy:
\begin{equation}
         \mathbf{e}_{max} - \bar{\mathbf{e}}_c = -\sum\nolimits_{\mathbf{e}_{i}\neq\mathbf{e}_{max}}(\mathbf{e}_{i} - \bar{\mathbf{e}}_c).
    \end{equation}
Taking the squared L2-norm of both sides and applying the Cauchy-Schwarz inequality gives:
    \begin{equation}
    \label{eq:ineq}
        \sum_{\mathbf{e}_{i}\neq\mathbf{e}_{max}}||(\mathbf{e}_{i} - \bar{\mathbf{e}}_c)||^2_2 \geq \frac{\left\|\sum_{\mathbf{e}_{i}\neq\mathbf{e}_{max}}(\mathbf{e}_{i} - \bar{\mathbf{e}}_c)\right\|^2_2}{n_c-1} = \frac{s_{max}^2}{n_c-1}.
    \end{equation}
    Based on the definition of $A_c$, $s_{max}$, and Eq.~\eqref{eq:ineq}, we rearrange the equation for $s_{max}$ and have:
    \begin{equation}
        s_{max} \leq \sqrt{A_c(n_c-1)} = s_c
    \end{equation}
    \let\qed\relax
\end{proof}
    \vspace{-4mm}
\begin{thm}[Model generalizability in binary-class setting]
\label{thm:main}
    Let  $A_{c_1}, A_{c_2}$ be the alignment of embeddings from classes $c_1$, $c_2$, and $\sum_{j=1}^d\sigma_j^2 = \sigma_{sum}^2$ the cumulative noise variance across all dimensions in the embedding space. If the inter-class distance satisfies $||\mathbf{w}_{c_1c_2}|| \geq 2\max \{s_{c_1}, s_{c_2}\}$, then under the noise arising from train-test distribution discrepancies, the probability $P_{c_1c_2} $ that an embedding of class $c_1$ or $c_2$ crosses the decision boundary $B$ satisfies:
    \begin{equation}
    \label{eq:thm}
        P_{c_1c_2} \leq 2\Phi\left(-\frac{||\mathbf{w}_{c_1c_2}||\cdot\left(||\mathbf{w}_{c_1c_2}||-2\max \{s_{c_1}, s_{c_2}\}\right)}{2|w_{c_1c_2}|_{max}\cdot\sigma_{sum}} \right),
    \end{equation}
where $\Phi$ is the cumulative distribution function of the standard normal distribution, $s_{c_1}, s_{c_2}$ are the intra-class distance upper bounds of classes $c_1$ and $c_2$, and $|w_{c_1c_2}|_{max}$ denotes the maximum absolute value in $\mathbf{w}_{c_1c_2}$, same as in $D_E$ in Eq.~\eqref{eq:even-diverge}.
\end{thm}
\begin{proof}[Proof]
    For brevity, we assume unit-norm centroids, and the unnormalized case can be incorporated as well.  We define the most vulnerable embedding in class $c_1$ as $\mathbf{e}_{c_1}^{'}=\bar{\mathbf{e}}_{c_1} - \frac{s_{c_1}\cdot\mathbf{w}_{c_1c_2}}{||\mathbf{w}_{c_1c_2}||} + \mathbf{n}$, the one most susceptible to crossing the decision boundary under noise $\mathbf{n}$ and being misclassified. We define an auxiliary variable $Z$ as the dot product between perturbed embedding $\mathbf{e}_{c_1}^{'}$ and inter-class distance vector $\mathbf{w}_{c_1c_2}$.
    \begin{equation}
    \label{eq:Z}
        Z = \mathbf{w}_{c_1c_2}^\top\mathbf{e}_{c_1}^{'} = \mathbf{w}_{c_1c_2}^\top(\bar{\mathbf{e}}_{c_1} - \frac{s_{c_1}\cdot\mathbf{w}_{c_1c_2}}{||\mathbf{w}_{c_1c_2}||}) + \mathbf{w}_{c_1c_2}^\top \mathbf{n}.
    \end{equation}
When $\mathbf{e}_{c_1}^{'}$ crosses the decision boundary, it forms an angle exceeding 90 degrees with $\mathbf{w}_{c_1c_2}$, resulting in a negative dot product ($Z<0$). Hence the probability $P_{c_1}$ that $\mathbf{e}_{c_1}^{'}$ crosses the decision boundary is equivalent to $P(Z<0)$.
\begin{equation}
\label{eq:pc1}
    P_{c_1} = P(Z<0) = \Phi\left(\frac{||\mathbf{w}_{c_1c_2}||\cdot(2 s_{c_1}-||\mathbf{w}_{c_1c_2}||)}{2\sqrt{\sum\limits_{j=1}^d(w_{c_1c_2}^{(j)})^2\sigma_j^2}}\right),
\end{equation}
where $\Phi$ is the standard normal CDF. Since $||\mathbf{w}_{c_1c_2}|| \geq 2\max \{s_{c_1}, s_{c_2}\}$, the numerator is non-positive, so $P_{c_1}$ peaks when the denominator is maximized. Given $\sum_{j=1}^d\sigma_j^2 = \sigma_{sum}^2$, this occurs when the per-dimension noise variances $\sigma_j^2$ satisfy: 
\begin{equation}
\label{eq:sigma_max}
    \sigma_j^2 = 
    \begin{cases} 
    \sigma_{sum}^2, & \text{if } j = \arg\max_j |w_{c_1c_2}^{(j)}| \\
    0, & \text{otherwise}
    \end{cases},
\end{equation}
We derive the upper bound of $P_{c_1}$ when Eq.~\eqref{eq:sigma_max} is satisfied.
\begin{equation}
    P_{c_1} \leq \Phi\left(-\frac{||\mathbf{w}_{c_1c_2}||\cdot(||\mathbf{w}_{c_1c_2}|| -2 s_{c_1})}{2|w_{c_1c_2}|_{max}\cdot\sigma_{sum}}\right).
\end{equation}
By the symmetry of centroids $\bar{\mathbf{e}}_{c_1}$ and  $\bar{\mathbf{e}}_{c_2}$ about the decision boundary $B$, the probability $P_{c_2}$ of class $c_2$ embeddings crossing the boundary satisfies:
\begin{equation}
    P_{c_2} \leq \Phi\left(-\frac{||\mathbf{w}_{c_1c_2}||\cdot(||\mathbf{w}_{c_1c_2}|| -2 s_{c_2})}{2|w_{c_1c_2}|_{max}\cdot\sigma_{sum}}\right).
\end{equation}
Since $P_{c_1c_2}$ is the probability that an embedding of class $c_1$ or $c_2$ crosses the decision boundary, the union bound gives $P_{c_1c_2} \leq P_{c_1} + P_{c_2}$. Bounding $s_{c_1}$, $s_{c_2}$ with $\max \{s_{c_1}, s_{c_2}\}$:
    \begin{equation}
        P_{c_1c_2} \leq 2\Phi\left(-\frac{||\mathbf{w}_{c_1c_2}||\cdot\left(||\mathbf{w}_{c_1c_2}||-2\max \{s_{c_1}, s_{c_2}\}\right)}{2|w_{c_1c_2}|_{max}\cdot\sigma_{sum}} \right).
    \end{equation}
\let\qed\relax
\end{proof}
\vspace{-1mm}
\noindent\textbf{Interpretation of Theorem~\ref{thm:main}}.   A lower crossing probability $P_{c_1c_2}$ under perturbation means fewer classification errors under train–test distribution discrepancy, i.e., better generalizability. The expression of $P_{c_1c_2}$ in Eq.~\eqref{eq:thm} explicitly quantifies how alignment ($A$), divergence, and evenness ($D_E$) affect model generalizability, supporting our \methodname design in Eq.~\eqref{eq:gen_ours}.\newline
\noindent \textbf{Alignment:} The probability $P_{c_1c_2}$ in Eq.~\eqref{eq:thm} decreases as $s_{c_1}$ and $ s_{c_2}$ decrease, and $s_c$ reflects the intra-class distance $A_c$ of embeddings in class $c$ (Lemma~\ref{lem:s}). Smaller $A_c$ across classes lowers the alignment value $A = \frac{1}{|\mathcal{C}|}\sum_{c\in \mathcal{C}}A_c$, so embeddings with smaller alignment $A$ have lower probability $P_{c_1c_2}$ of crossing the decision boundary. This aligns with our $\methodname$ design in Eq.~\eqref{eq:gen_ours}: VFL models with smaller alignment $A$ indicate better generalizability.\newline
\noindent \textbf{Divergence and Evenness:} The probability $P_{c_1c_2}$ decreases as the inter-class distance $||\mathbf{w}_{c_1c_2}||$ increases and the $|w_{c_1c_2}|_{max}$ decreases. A larger $||\mathbf{w}_{c_1c_2}||$ means the embedding centroids of different classes are more distant, and a smaller  $|w_{c_1c_2}|_{max}$ implies fewer dominant values in $\mathbf{w}_{c_1c_2}$.  This matches our \methodname design in evenness-aware divergence $D_E$ in Eq.~\eqref{eq:even-diverge}--\eqref{eq:gen_ours}: VFL models with larger $||\mathbf{w}_{c_1c_2}||$ and smaller $|w_{c_1c_2}|_{max}$ yield a larger $D_E$, indicating better generalizability.
 
 To extend the generalizability analysis from the binary-class case (Theorem~\ref{thm:main}) to the multi-class setting, we define $P$ as the probability that an embedding from any class crosses at least one decision boundary, characterizing multi-class model generalizability. We derive the upper bound of $P$ in Theorem~\ref{thm:multi}.
\begin{thm}[Model generalizability in multi-class setting]
\label{thm:multi}
    Let $\sum_{j=1}^d\sigma_j^2 = \sigma_{sum}^2$ be the cumulative noise variance across all dimensions in the embedding space. If all inter-class distances satisfy $||\mathbf{w}_{c_ic_j}|| \geq 2\max \{s_{c_i}, s_{c_j}\}$ for all $c_i\neq c_j$, then under the noise arising from train-test distribution discrepancies, the probability $P$ that an embedding of any class $c_i\in\mathcal{C}$ crosses at least one decision boundary satisfies:
    \begin{equation}
    \label{eq:thm-multi}
        P\leq\min\left\{1,\sum_{1\leq i<j\leq |\mathcal{C}|} P_{c_i c_j}\right\},
    \end{equation}
where $P_{c_ic_j}$ denotes the probability that an embedding of class $c_i$ or $c_j$ crosses the decision boundary between them, bounded by Theorem~\ref{thm:main}.
\end{thm} 
\vspace{-2mm}
\noindent\textbf{Proof and interpretation.} Theorem~\ref{thm:multi} extends the binary-class analysis to the multi-class setting via a union bound over all pairwise boundary-crossing events. The resulting upper bound on $P$ increases monotonically with each pairwise probability $P_{c_i c_j}$ in Theorem~\ref{thm:main}. Therefore, reducing the pairwise boundary-crossing probabilities  $P_{c_i c_j}$ in Eq.~\eqref{eq:thm} tightens the multi-class upper bound on the probability $P$ in Eq.~\eqref{eq:thm-multi}. Hence the effect of alignment, divergence, and evenness on model generalizability interpreted for Theorem~\ref{thm:main} above carries over naturally to the multi-class setting. We examine the separation condition ($||\mathbf{w}_{c_ic_j}|| \geq 2\max \{s_{c_i}, s_{c_j}\}$) stated in Theorems~\ref{thm:main} and \ref{thm:multi} during VFL training and find that it holds for all class pairs in 18 of 20 evaluated epochs on CIFAR100 (ResNet18) and 14 of 15 epochs on Avazu (W\&D).

        \section{Experiment}
\label{sec:exp}

\subsection{Experiment Setup}
\label{subsec:exp_setup}
We compare \methodname with four generalizability metrics: (1) Negative supervised contrastive loss \textbf{(NCL)}~\cite{khosla2020supervised}, a representative loss capturing embedding's alignment and divergence. (2) Validation accuracy \textbf{(Val.5, Val.10, Val.20)} measured on validation sets sampled at three different proportions ($5\%, 10\%, 20\%$) of the complete training dataset. To account for sampling variability, we report the average validation accuracy over three independent samplings per proportion.

\noindent\textbf{Datasets, models, and feature partition.} As summarized in Table~\ref{tab:exp_config}, we consider four datasets spanning different modalities, including the image (CIFAR100), tabular (Cancer~\cite{breast_cancer_14} and Avazu~\cite{qu2018product}), and graph (Cora~\cite{monti2017geometric}) in our experiments. 
For each dataset, we use all baseline metrics and our \methodname to monitor model generalizability during the training, and assess the generalizability across different trained models, whose bottom models differ in architecture or complexity. We note that ResNet1 and ResNet2 are different in the residual block design~\cite{he2016deep}, and all VFL models adopt MLP-2 as the top model~\cite{liu2024vertical}. For feature partition, the features of each training sample are split into $K$ parts, and assigned to $K$ VFL
parties.
\newline
\noindent\textbf{Evaluation criterion.} 
We use test accuracy to represent a model's ground-truth generalizability. An ideal generalizability metric should exhibit \textit{high monotonic correlation} with test accuracies. To quantify this correlation and assess which metric can more accurately reflect model generalizability, we adopt Spearman's rank correlation coefficient, referred to as \textit{Spearman coefficient $r_s\in[-1,1]$}. It measures the rank agreement between a metric's ordering of models and their ordering by test accuracy. If the ranking of models by the metric is more similar to the ranking by test accuracy, $r_s$ approaches 1 ($r_s = 1$ for identical ranking), indicating the metric's greater capability to reflect generalizability. We report the $r_s$ between test accuracies and each generalizability metric (\methodname, Val.5, Val.10, Val.20, NCL) averaged over five independent trials with different random seeds.
\setlength{\tabcolsep}{3pt}
\begin{table}[t]
\caption{Datasets, models, and feature partition settings. \# denotes the quantity of the variable. Numbers in the `Bottom Models' column denotes the number of models with identical network architectures but different complexity levels.}
\begin{small}
\begin{tabular}{cccccc}
\toprule
                                                    & \begin{tabular}[c]{@{}c@{}}\# of training\\ samples\end{tabular} & \begin{tabular}[c]{@{}c@{}}\# of\\ features\end{tabular} & \begin{tabular}[c]{@{}c@{}}\# of \\ Parties\end{tabular} & \begin{tabular}[c]{@{}c@{}}Feature\\ Partition\end{tabular} & \begin{tabular}[c]{@{}c@{}}Bottom\\ Models\end{tabular}                   \\ \hline
\begin{tabular}[c]{@{}c@{}}CIFAR100\\ (Image)\end{tabular} & 50000                                                            & 3072                                                     & 4                                                        & 768$\times$4                                                     & \begin{tabular}[c]{@{}c@{}}ResNet1(3)\\ ResNet2(2)\\ ViT(2)\end{tabular} \\ \hline
\begin{tabular}[c]{@{}c@{}}Cancer\\ (Tabular)\end{tabular}  & 454                                                              & 30                                                       & 3                                                        & 10$\times$3                                                      & MLP (7)                                                                   \\ \hline
\begin{tabular}[c]{@{}c@{}}Cora\\ (Graph)\end{tabular}      & 140                                                              & 1432                                                       & 2                                                        & 716$\times$2                                                     & GCN (6)                                                                   \\ \hline
\begin{tabular}[c]{@{}c@{}}Avazu\\ (Tabular)\end{tabular}      & 727722                                                              & 22                                           & 4                                                        & [5, 5, 5, 7]                                                    & \begin{tabular}[c]{@{}c@{}}MLP(3)\\ W\&D(2)\end{tabular}                                                                   \\
\bottomrule
\end{tabular}
\end{small}
\label{tab:exp_config}
\vspace{-4mm}
\end{table}
\subsection{Main Results}
\label{subsec:main_result}
In this section, we compare our \methodname metric against other generalizability metrics, 
both for monitoring generalizability during the training and distinguishing generalizability across multiple trained models with distinct designs and complexities.

\noindent\textbf{Monitor generalizability in VFL model training.}
In the monitoring scenario, a desirable generalizability metric should maintain a strong monotonic relationship with model's ground-truth generalizability (test accuracy) throughout training. This enables VFL practitioners to rank  intermediate checkpoint models and apply early stopping when generalizability peaks.

Table~\ref{tab:main_result_single} reports the Spearman coefficients ($r_s$) and the final model test accuracy (FTA), comparing our \methodname with baseline metrics. A larger $r_s$ indicates that the metric ranks the generalizability of intermediate models more accurately.
Across all datasets, \methodname achieves the highest or tied-highest correlation ($r_s$) with generalizability, outperforming baseline metrics in monitoring generalizability during the training progress.
\begin{table}[t]
\centering
\caption{
Spearman correlation coefficients ($r_s$) between each metric and the test accuracy, and the final test accuracy (FTA) of the VFL model. $r_s$ measures the generalizability monitoring capability of each metric, and the FTA decrease depicts the model degradation induced by validation sets.
}
\setlength{\tabcolsep}{5pt}
\begin{small}
\begin{tabular}{lccccc>{\columncolor{blue!10}}c}
\toprule
\multicolumn{2}{c}{\begin{tabular}[c]{@{}c@{}}\end{tabular}} & Val.5     & Val.10    & Val.20 & NCL    & \methodname  \\ \hline
\multirow{2}{*}{CIFAR}                          & $r_s$                              & 0.964   & 0.955   & 0.988 & 0.985  & \textbf{0.992}      \\ 
                                                    & FTA(\%)                          & 41.23 & 40.44 & 38.61 & \textbf{42.40} &\textbf{42.40}    \\ \hline
\multirow{2}{*}{Cancer}                             & $r_s$                              & 0.976   & 0.985   & 0.992 & 0.939  & \textbf{0.994}      \\ 
                                                    & FTA(\%)                          & 91.23 & 88.60 & 79.82 & \textbf{93.86} &  \textbf{93.86}    \\ \hline
\multirow{2}{*}{Cora}                               & $r_s$                              & 0.969   & 0.991   & \textbf{0.996} & 0.975 & \textbf{0.996}      \\  
                                                    & FTA(\%)                          & 81.14 & 80.72 & 70.86 & \textbf{81.68} & \textbf{81.68}    \\ \hline
\multirow{2}{*}{Avazu}                              & $r_s$                              & 0.971   & 0.984   & 0.989   & 0.975 & \textbf{0.991}      \\  
                                                    & FTA(\%)                          & 82.11 & 81.73 & 79.72 & \textbf{83.35}&  \textbf{83.35}    \\ \bottomrule
\end{tabular}
\end{small}
\label{tab:main_result_single}
\vspace{-0.3cm}
\end{table}
\begin{figure}[t]
    \centering
     \includegraphics[width=0.48\textwidth]{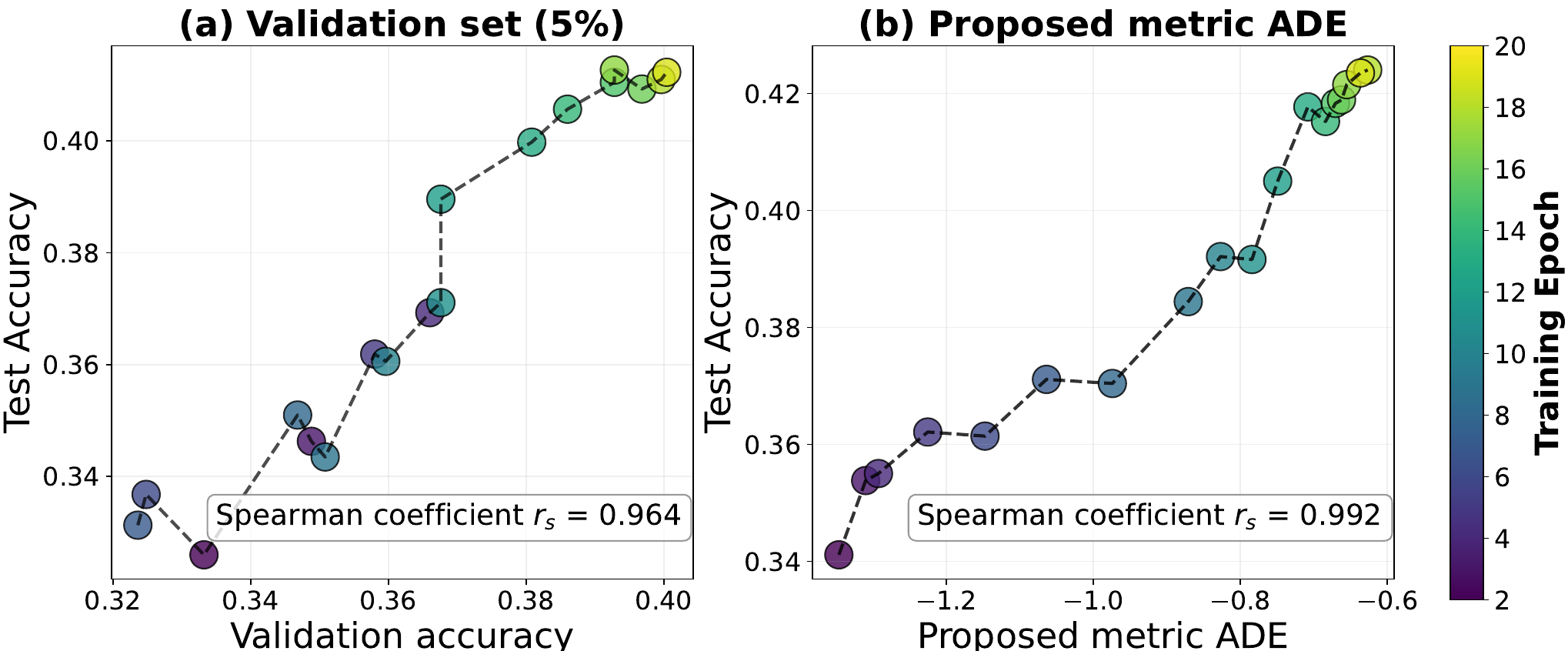}
    \caption{Relationship between generalizability metrics (x-axis) and test accuracy (y-axis) during training in CIFAR100. 
    An ideal generalizability metric (x-axis) should show a monotonically increasing trend as test accuracy (y-axis) improves, without sharp turns or local reversals.
    The color of the dots denotes models in different epochs, indicating training progress.}
    \label{fig:gen_track_single}
    \vspace{-0.5cm}
\end{figure}
More importantly, Table~\ref{tab:main_result_single} reveals a clear limitation of validation-set-based metrics (Val.5, Val.10, Val.20). 
While a larger validation set generally enhances correlation between validation accuracy and test accuracy (higher $r_s$), it leads to a 0.5\%--14.0\% drop in final test accuracy. Allocating more data to validation improves the generalizability estimation, but it also reduces the data available for training, thus degrading the model performance. 
In contrast, \methodname and NCL require no held-out training data for validation and incur no performance loss. The results in Tab.~\ref{tab:main_result_single} are obtained with the representative model of each dataset: ResNet-18 for CIFAR100, MLP2-32 for Cancer, GCN-256 for Cora, and W\&D-dense~\cite{cheng2016wide} for Avazu.

To better illustrate how \methodname monitors generalizability in training, Fig.~\ref{fig:gen_track_single} visualizes the epoch-wise values of test accuracy (y-axis) and generalizability metrics (x-axis). The smooth curve in Fig.~\ref{fig:gen_track_single}-right without sharp turns or local reversals shows that \methodname has a stronger monotonic correlation with test accuracy than validation accuracy (Fig.~\ref{fig:gen_track_single}-left), demonstrating greater capability to monitor generalizability in VFL training. 

\begin{figure}[t]
	\centering
	\includegraphics[width=0.48\textwidth]{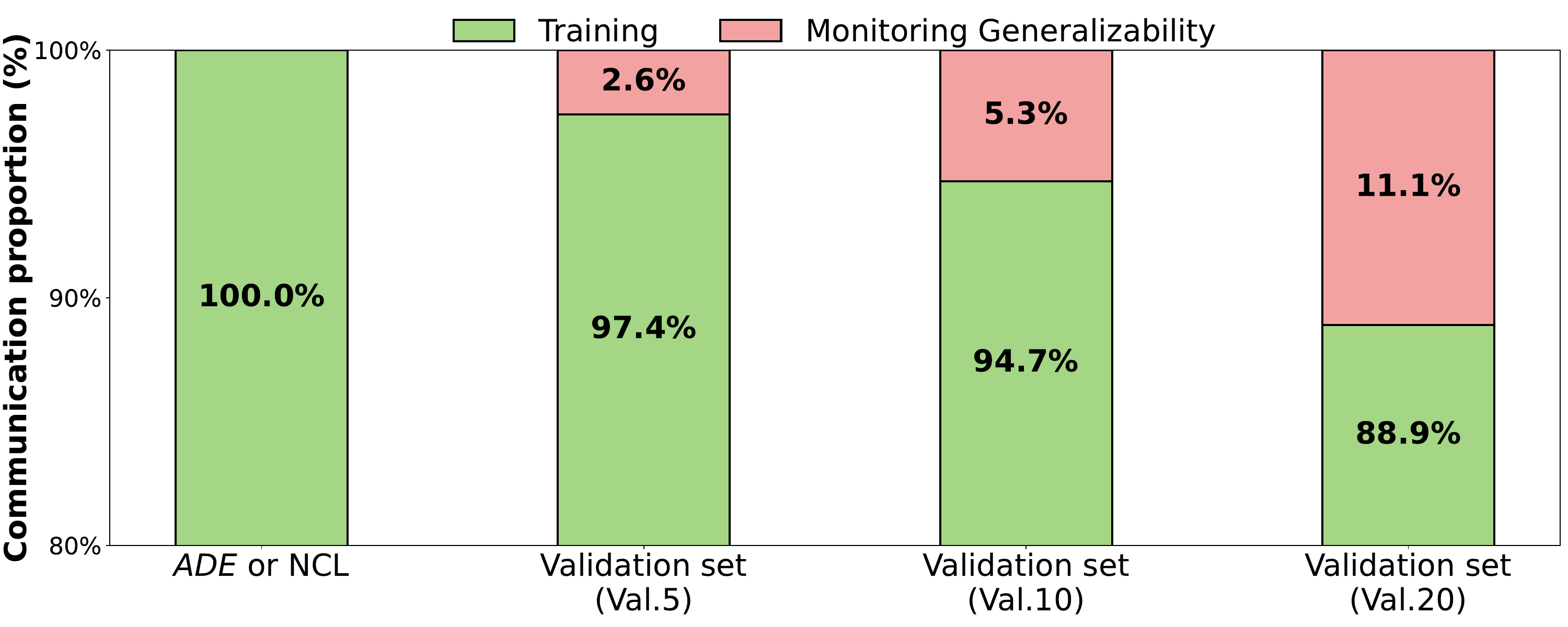}
	\caption{Proportions of total communication cost for model training and generalizability evaluation using different metrics.}
	\label{fig:communication}
    \vspace{-5mm}
\end{figure}

Fig.~\ref{fig:communication} breaks down the communication cost (as a proportion of total bytes) between model training and monitoring generalizability under different metrics. Validation-set-based methods (Val.5, Val.10, Val.20) impose extra communication overhead since passive parties must upload embeddings from the validation data to the active party after every training epoch, and this overhead grows linearly with the validation-set size. It reaches up to 11.1\% of the total cost when the validation set is 20\% of the complete training data. In contrast, our \methodname and NCL are computed from the embeddings already communicated during regular VFL training (see Fig.~\ref{fig:method_compare}), so all communication resources can be devoted to model training.

\begin{figure}[t]
	\centering
	\begin{subfigure}[t]{0.48\linewidth}
		\includegraphics[width=\textwidth]{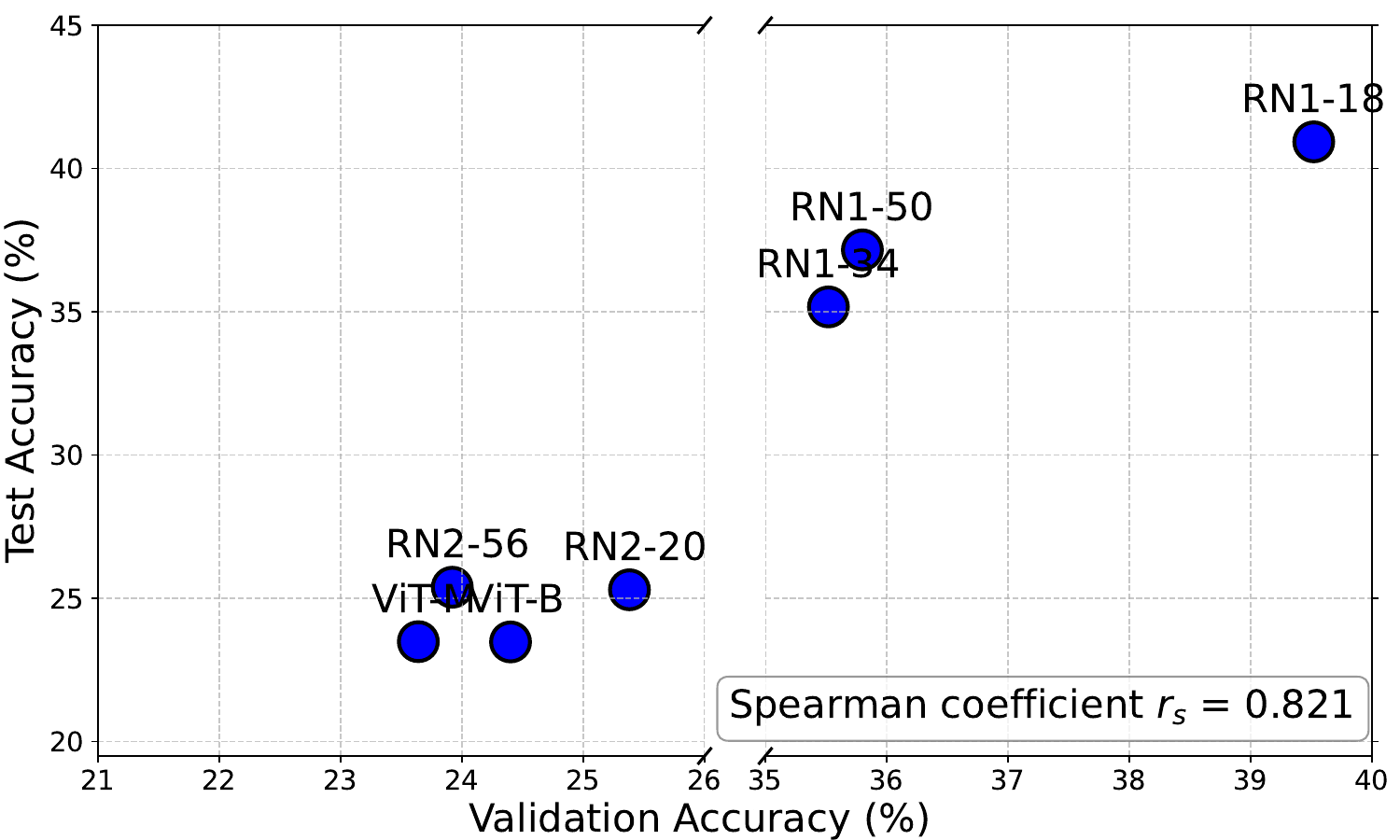}
		\caption{Validation set (5\%)}
        \label{fig:val5_multi}
	\end{subfigure}
	\begin{subfigure}[t]{0.48\linewidth}
		\includegraphics[width=\textwidth]{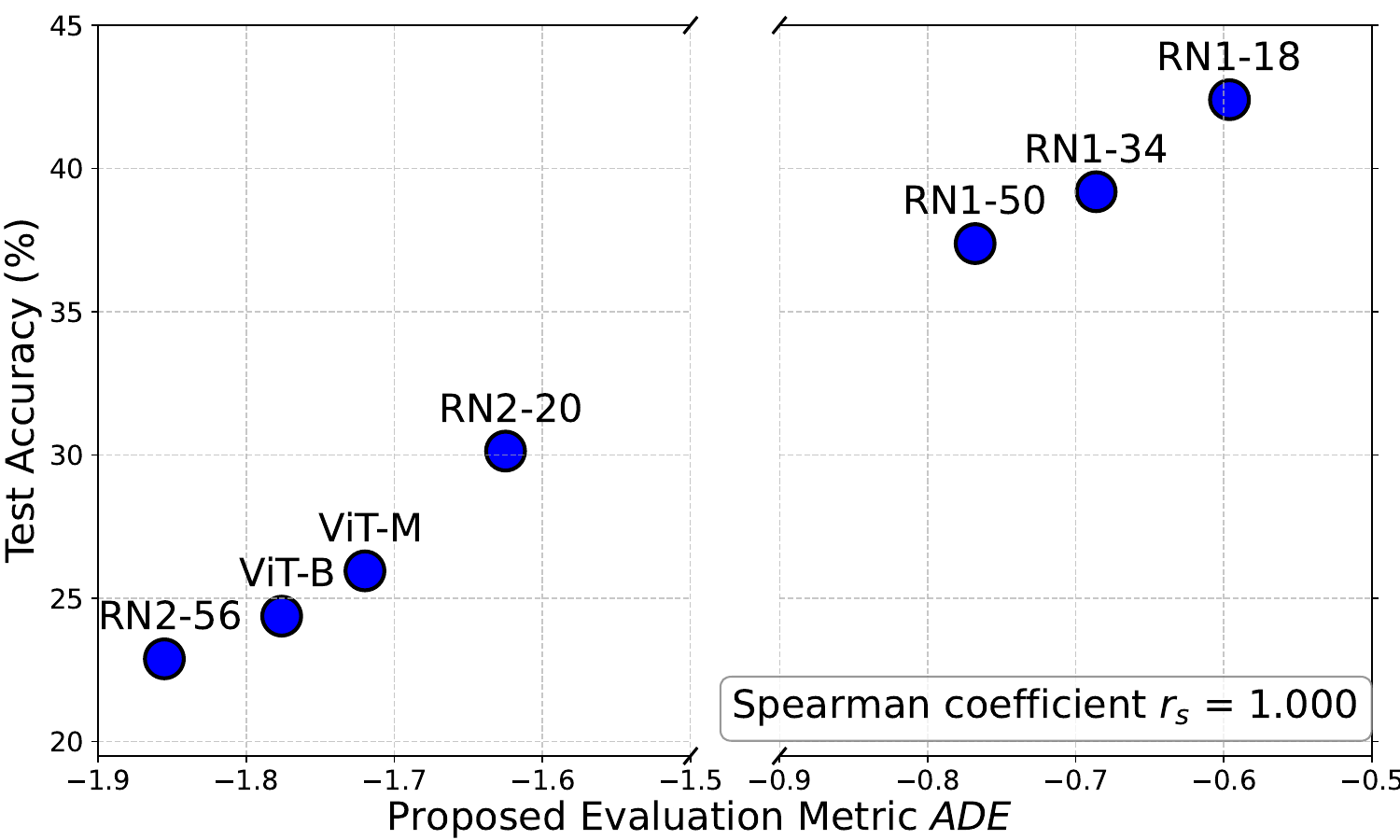}
		\caption{Proposed metric \methodname}
        \label{fig:ge_multi}
	\end{subfigure}    
	\caption{Relationship between generalizability metrics (x-axis) and test accuracy (y-axis) across models on CIFAR100. An ideal generalizability metric (x-axis) should show a monotonically increasing trend as test accuracy (y-axis) improves.}
	\label{fig:gen_track_multi}
    \vspace{-7mm}
\end{figure}

\noindent\textbf{Assess generalizability across diverse trained models.}
Besides monitoring generalizability during training, an ideal generalizability metric should also distinguish the generalizability across multiple trained VFL models with distinct designs. This is essential for selecting suitable models for a new dataset. We train multiple VFL models varying in architecture and complexity, as shown in the rightmost column in Table~\ref{tab:exp_config}. 
We compute the Spearman coefficient $r_s$ between the final test accuracy and each metric for all trained models. Table~\ref{tab:main_result_multi} shows that our \methodname attains the highest or tied-highest $r_s$ with test accuracy among all generalizability metrics. This implies that \methodname exhibits better correlation with model generalizability. 
Further, Table~\ref{tab:main_result_multi} shows that validation-set-based methods incur a 0.8\%--13.9\% drop in the average final test accuracy (AFTA) across all trained models. Fig.~\ref{fig:gen_track_multi} visualizes the generalizability assessment of seven trained VFL models in CIFAR100. Fig.~\ref{fig:ge_multi} shows that \methodname achieves perfect rank correlation ($r_s=1.0$) with the test accuracy of seven VFL models, whereas the validation accuracy (Val.5) yields inconsistent ranking. In Fig.~\ref{fig:val5_multi},  ViT-B exhibits a higher validation accuracy than ResNet56, yet it has a lower test accuracy.

\begin{table}[t]
\centering
\caption{The Spearman coefficients $r_s$ and the average final model test accuracy (AFTA) for assessing generalizability across multiple trained models. $r_s$ reflects the generalizability evaluation capacity of each metric. The AFTA decrease depicts model degradation induced by increasing validation sets.
}
\setlength{\tabcolsep}{5pt}
\begin{small}
\begin{tabular}{lccccc>{\columncolor{blue!10}}c}
\toprule
\multicolumn{2}{c}{\begin{tabular}[c]{@{}c@{}}\end{tabular}} & Val.5     & Val.10    & Val.20  & NCL  & \methodname \\ \hline
\multirow{2}{*}{CIFAR}                          & $r_s$                              & 0.821   & 0.960   & 0.928 & 0.959  & \textbf{1.000}      \\ 
                                                    & AFTA(\%)                          & 30.13 & 29.46 & 27.77 & \textbf{31.76}  & \textbf{31.76}  \\ \hline
\multirow{2}{*}{Cancer}                             & $r_s$                              & 0.955   & 0.962   & \textbf{1.000} & \textbf{1.000}  & \textbf{1.000}      \\ 
                                                    & AFTA(\%)                          & 90.11 & 86.93 & 78.18&\textbf{92.12} & \textbf{92.12}    \\ \hline
\multirow{2}{*}{Cora}                               & $r_s$                              & 0.765   & 0.938   & \textbf{1.000}  & 0.826 & \textbf{1.000}      \\  
                                                    & AFTA(\%)                            & 73.76 & 73.25 & 65.57 &\textbf{75.03} & \textbf{75.03}    \\ \hline
\multirow{2}{*}{Avazu}                              & $r_s$                              & 0.900   & \textbf{1.000}   & \textbf{1.000} & \textbf{1.000}   & \textbf{1.000}      \\  
                                                    & AFTA(\%)                            & 80.38 & 79.13 & 77.37&\textbf{81.19} & \textbf{81.19}   \\ \bottomrule
\end{tabular}
\end{small}
\label{tab:main_result_multi}
\vspace{-3mm}
\end{table}
\subsection{Ablation and Controlled Experiments}
\label{subsec:ablation}
\begin{table}[t]
\begin{small}
\caption{The Spearman coefficients $r_s$ of alignment $-\sqrt{A}$, evenness-aware divergence $-1/D_E$, $-\sqrt{A}/D$, and \methodname. Minus signs are omitted from the column headers for space.}
\centering
\scalebox{0.97}{
\begin{tabular}{lccc>{\columncolor{blue!10}}cccc>{\columncolor{blue!10}}c}
\toprule
         & \multicolumn{4}{c}{Monitor in the training} & \multicolumn{4}{c}{Assess trained models} \\
         \cmidrule(r){2-5}\cmidrule(l){6-9}
Dataset  & $\sqrt{A}$      & $1/D_E$  & $\sqrt{A}/D$& \methodname           & $\sqrt{A}$      & 
$1/D_E$    & $\sqrt{A}/D$ & \methodname             \\
\midrule
CIFAR & 0.834     & 0.905  & 0.989 & \textbf{0.992}  & 0.107       & 0.357  & 0.961  & \textbf{1.000}    \\
Cancer   & 0.619    & 0.540 & 0.941 & \textbf{0.994}  & 0.467       & 0.654  & \textbf{1.000}  & \textbf{1.000}    \\
Cora     & 0.447     & 0.781 & 0.972 & \textbf{0.996}  & 0.314       & 0.142  & 0.833  & \textbf{1.000}    \\
Avazu    & 0.508     & 0.714 & 0.975 & \textbf{0.991}  & 0.400       & \textbf{1.000} & \textbf{1.000}   & \textbf{1.000}    \\ 
\bottomrule
\end{tabular}
}
\label{tab:ablation1}
\end{small}
\vspace{-5mm}
\end{table}
To assess the individual contribution of alignment ($A$) and evenness-aware divergence ($D_E$) in generalization evaluation, we adopt $-\sqrt{A}$ and $-1/D_E$ as standalone metrics and compare them against the full $\methodname = -\frac{\sqrt{A}}{D_E}$. Table~\ref{tab:ablation1} reports the Spearman coefficients $r_s$ between each metric and test accuracy. The results show that \methodname outperforms $-\sqrt{A}$ and $-1/D_E$ for monitoring generalizability of single-model training and for assessing generalizability across multiple trained models. When $-\sqrt{A}$ and $-1/D_E$ are individually employed to assess model generalizability, their efficacy is generally limited. Moreover,  \methodname outperforms $-\sqrt{A}/D$ in most settings, showing that the directional information captured by evenness is crucial for assessing VFL model generalizability.

\begin{figure}[t]
	\centering
	\includegraphics[width=0.48\textwidth]{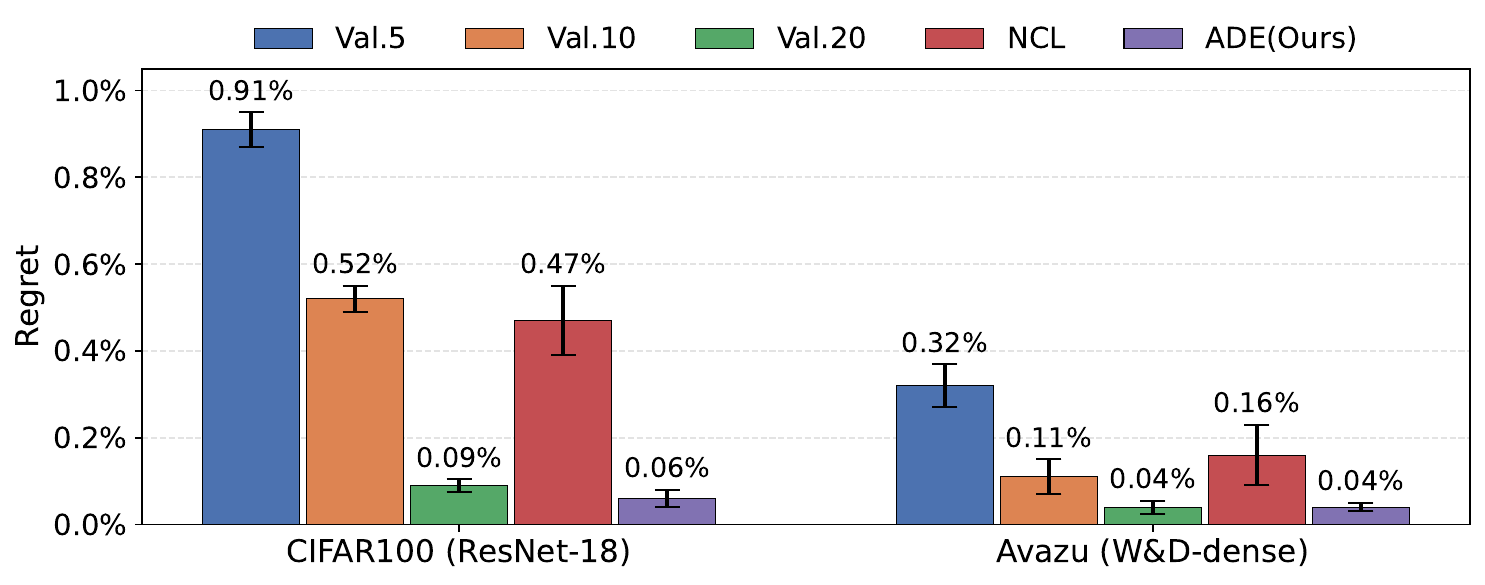}
	\caption{Checkpoint-selection regret $R$ under identical training trajectories. Lower $R$ indicates that the checkpoint model selected by the metric is closer to the oracle checkpoint.}
	\label{fig:regret}
    \vspace{-5mm}
\end{figure}

To decouple \methodname's generalizability assessment advantage from its data-efficiency benefit (\textit{i.e.,} eliminating the held-out validation set), we further compare \methodname against all baseline metrics under identical training data conditions (using only 80\% of the complete training data, same as Val.20). Table~\ref{tab:ablation_same_budget} demonstrates that \methodname also delivers robust generalizability evaluation under this fixed training budget setting, both in training-time monitoring and post-training assessment. Beyond this, we evaluate the checkpoint-selection capability of each generalizability metric using the same set of saved checkpoint models from the VFL training trajectory. Each metric selects the checkpoint at which its value is highest, and we define the selection regret as $R = \text{Acc}(c_o)-\text{Acc}(c_m)$, where $c_o$ is the oracle checkpoint with the highest test accuracy (Acc) and $c_m$ is the checkpoint selected by the metric. A lower $R$ indicates more accurate checkpoint selection. Fig.~\ref{fig:regret} reports the regret of all metrics, averaged over five independent training trajectories in CIFAR100 and Avazu. The results show that \methodname obtains the lowest average regret among all evaluated metrics, demonstrating that \methodname can select checkpoint models closer to the oracle than other baseline metrics, which is important in practical VFL deployment.
\subsection{Enhancing VFL Model Generalizability}
\label{subsec:enhance_vfl}
To investigate \methodname's potential for enhancing model generalizability during the VFL training, we incorporate \methodname as a regularizer into the loss function $\mathcal{L}= \mathcal{L}_{\text{CE}} + \lambda\mathcal{L}_A$, where $\mathcal{L}_{\text{CE}}$ is the cross-entropy loss for classification, and $\mathcal{L}_A$ is the regularization term. We adopt CL (Contrastive Loss) and vanilla VFL for comparison. For \methodname, $\mathcal{L}_A =\sqrt{A}/D_E$, minimizing it maximizes $-\sqrt{A}/D_E$ in Eq.~\eqref{eq:gen_ours}, thus improving generalizability. For CL, $\mathcal{L}_A = -\text{NCL}$ in~\cite{khosla2020supervised}. For vanilla VFL, $\mathcal{L}_A=0$. We tune the hyperparameter $\lambda$ over $\{0.1, 0.01, 0.001\}$ using each method's own metric computed on training embeddings, yielding $0.01$ for CL and $0.001$ for \methodname. Each dataset uses a representative model: ResNet-18 for CIFAR100, MLP2-32 for Cancer, GCN-256 for Cora, and W\&D-dense for Avazu. 
We report the final test accuracy averaged over three trials with different random seeds. Table~\ref{tab:improve_ge_vfl} shows that incorporating \methodname or CL as a regularizer consistently enhances model generalizability, yielding test accuracy improvements of 0.02\%--1.59\% across all datasets. Further, \methodname outperforms CL in the majority of cases, indicating that the evenness property captured by \methodname but neglected by CL also plays a crucial role in improving VFL model generalizability.
\begin{table}[t]
\begin{small}
\centering
\caption{The Spearman coefficient $r_s$ between generalizability metrics and test accuracy (Identical training budgets).}
\scalebox{0.97}{
\begin{tabular}{lccc>{\columncolor{blue!10}}cccc>{\columncolor{blue!10}}c}
\toprule
         & \multicolumn{4}{c}{Monitor in the training} & \multicolumn{4}{c}{Assess trained models} \\
         \cmidrule(r){2-5}\cmidrule(l){6-9}
Dataset  & Val.10     & Val.20     &  NCL  & \methodname           & Val.10      & Val.20      & NCL
   & \methodname             \\
\midrule
CIFAR & 0.945   & 0.988   & 0.972  & \textbf{0.989}  & 0.962    & 0.928    & 0.958    & \textbf{0.989}    \\
Cancer   & 0.965   & 0.992   & 0.937  & \textbf{0.994}  & 0.959    & \textbf{1.000}    & \textbf{1.000}   & \textbf{1.000}    \\
Cora     & 0.989   & \textbf{0.996}   & 0.965  & 0.995  & 0.937    & \textbf{1.000}    & 0.811    & \textbf{1.000}    \\
Avazu    & 0.973   & 0.989   & 0.975  & \textbf{0.991}  & \textbf{1.000}    & \textbf{1.000}    & \textbf{1.000}    & \textbf{1.000}    \\ 
\bottomrule
\end{tabular}
}
\label{tab:ablation_same_budget}
\end{small}
\vspace{-3mm}
\end{table}
\begin{table}[t]
\caption{Final test accuracy (\%) with different regularization terms in the training loss. \textbf{Bold} marks the highest value per dataset and \underline{underlined} marks the second-highest.}
\centering
\begin{tabular}{lcccc}
\toprule
            & \multicolumn{1}{c}{CIFAR100} 
            & \multicolumn{1}{c}{Cancer} 
            & \multicolumn{1}{c}{Cora} 
            & \multicolumn{1}{c}{Avazu} \\ 
\hline
Vanilla VFL 
& 42.40{\tiny $\pm$0.16} & 93.86{\tiny $\pm$0.01} & 81.68{\tiny $\pm$0.10} & 83.35{\tiny $\pm$0.27}  \\

VFL + CL   
& \underline{42.85{\tiny $\pm$0.73}} & \textbf{93.98{\tiny $\pm$0.04}} & \underline{81.90{\tiny $\pm$0.25}} & \underline{84.27{\tiny $\pm$0.23}} \\



\rowcolor{blue!10}
VFL + \methodname   
& \textbf{43.76{\tiny $\pm$0.19}} & \underline{93.88{\tiny $\pm$0.02}} & \textbf{82.10{\tiny $\pm$0.18}} & \textbf{84.94{\tiny $\pm$0.64}} \\ 
\bottomrule
\end{tabular}
\label{tab:improve_ge_vfl}
\vspace{-3mm}
\end{table}

        \section{Related work}
\label{sec:related}
\noindent\textbf{Vertical Federated Learning.} 
VFL represents a privacy-preserving paradigm for training models using complementary features distributed across multiple parties. It has drawn substantial attention in many privacy-sensitive applications, including recommendation systems~\cite{li2022privacy, cui2021exploiting}, finance~\cite{chen2021homomorphic}, healthcare~\cite{yu2024communication}, and wireless communications~\cite{niknam2020federated}. While existing VFL research has proposed various theoretical analyses of training efficiency~\cite{cai2022accelerating, zhang2022adaptive, shitimproved}, communication overhead~\cite{castiglia2022compressed, wang2023tvfl, wu2025pasta}, model privacy~\cite{li2023efficient, zhang2024privacy}, and sample alignment~\cite{shen2025build}, the theoretical investigation of VFL model generalizability remains relatively unexplored. To bridge this gap, in this paper, we provide a new perspective and a theoretical analysis framework to evaluate VFL model generalizability.

\noindent\textbf{Model Generalizability Analysis.} 
In deep learning, the canonical way to evaluate model generalizability is a model's prediction accuracy on a validation set held out from the training data. Beyond this, centralized learning has developed metrics to assess model generalizability through model criticality~\cite{chatterji2020the},  loss-landscape smoothness~\cite{foret2021sharpnessaware}, neural collapse~\cite{papyan2020prevalence}, and conditional entropy~\cite{tran2019transferability}. However, applying these metrics requires centralized access to complete model parameters or the complete training dataset, conflicting with the VFL setting in which features are vertically partitioned and each party’s local features remain undisclosed throughout training. In horizontal FL (HFL), prior work has analyzed model generalizability through client selection~\cite{ruan2024valuable, li2023fedsdg}, model staleness~\cite{liu2021adaptive, ma2021fedsa}, and hyperparameters such as mini-batch size~\cite{liu2023adacoopt, shi2022talk} and the number of local updates~\cite{wang2019adaptive}. However, HFL parties converge to a shared global model, whereas VFL parties hold different bottom-model parameters. This fundamental disparity renders the HFL generalizability evaluation methods and analyses inapplicable to VFL. Our proposed \methodname and its corresponding theoretical analysis are tailored to the VFL paradigm, offering a new theoretical tool for future investigations into VFL model generalizability. 





        \section{Conclusion}
\label{sec:conclusion}
This paper presents a new perspective for evaluating model generalizability in VFL through the lens of embedding quality analysis, eliminating the dependency on a held-out validation set that underlies existing methods. Building on this, we propose \methodname, a unified generalizability metric capturing three embedding properties (Alignment, Divergence, and Evenness) to characterize VFL model generalizability. Our theoretical analysis provides theoretical insight into how our proposed \methodname relates to model generalizability. Through extensive experiments on four datasets spanning diverse modalities, we show that \methodname enables more accurate generalizability evaluation in both training-time monitoring and post-training comparison. Unlike validation-set methods, \methodname requires no held-out training data, thereby preserving model performance and introducing no additional communication overhead.
        \clearpage
        \bibliographystyle{IEEEtran}
	\bibliography{main.bib}
\end{document}